# Abrupt thermomechanical transition enables light-driven muscle actuation for milligram-scale flight

Fan Liu[1], Qi Yang[2], Jian Hu[2], Duy Huynh[1], Jianfeng Yang[1], Bingnan Zhou[1], Leilei Song[1], Yinyin Bao[3], Wan Shou[4], Hao Zeng[1]*

**Affiliations:**

[1] Light Robots, Faculty of Engineering and Natural Sciences, Tampere University, P.O. Box 541, FI-33101 Tampere, Finland.

[2] State Key Lab of Advanced Optical Polymer and Manufacturing Technology, School of Polymer Science and Engineering, Qingdao University of Science and Technology, Qingdao 266042, China.

[3] Department of Chemistry, Faculty of Science, University of Helsinki, A. I. Virtasen Aukio 1, 00014 Helsinki, Finland.

[4] Department of Mechanical Engineering, University of Arkansas, Fayetteville, AR 72701, USA.

*Corresponding author. Email: hao.zeng@tuni.fi

**Abstract:**

Photomechanical polymers offer unique advantages for untethered control and miniaturization in actuators, yet their application in flying robotics has been hindered by limited actuation frequency and low power density. Here, we demonstrate that a type of liquid crystalline elastomer is capable of driving an actuator-wing hybrid to generate mean lift exceeding its own weight under modulated light field. This performance is enabled by the material’s abrupt thermomechanical transition, during which a smectic-mediated network conformational switching drives a reversible strain change of over 35% within a sub-degree temperature window. This thermomechanical sensitivity enables peak output power density reaching 4.1 kW $kg^{-1}$, high frequency oscillation in a fiber actuator up to 310 Hz. In a wing-actuator hybrid, the system flaps at 23 Hz producing a mean lift 1.6 time its own weight with low power consumption of only 13 mW. The results offer a light actuator pathway toward the first take-off of a milligram robot.

**One-Sentence Summary:**

An abrupt thermomechanical transition within sub-degree temperature window enables a light-driven liquid crystal elastomer to power flight-capable flapping motion in a milligram-scale actuator-wing hybrid.

# Main Text:

Light-induced deformation in responsive polymers provides a direct means of converting optical energy into mechanical motion (*1*). In such systems, light serves both as an energy source and as a control signal, triggering reversible shape morphing within the material (*2*). These polymers thus function as wirelessly controlled actuators, offering unique advantages in long-distance energy delivery, untethered control, and compatibility with miniaturized, soft-bodied robotic systems. Recent demonstrations include optically controlled devices capable of diverse locomotion (*3–6*), across scales from centimetres to micrometres (*7–9*), and navigating environments that span diverse Reynolds number regimes (*10*, *11*). Despite these advances, light-driven actuators have been long criticized for limited high-frequency actuation capability and low power densities compared with electrically driven counterparts such as dielectric elastomer or piezoelectric actuators (*12–14*).

Among the fastest light-responsive polymers are those operating via photothermal mechanisms (*2*), in which light absorption induces localized heating and triggers thermally induced deformation. Their intrinsic response timescale is governed primarily by heat generation and transport. At high modulation frequencies, however, the temperature excursion established within each cycle becomes small, making thermomechanical sensitivity - the strain generated per unit temperature change - critical for maintaining useful actuation (Supplementary Note 1.1). Most reported thermally actuated polymers, including two-way shape-memory polymers (*15*), liquid crystalline elastomers (LCEs) (*16*, *17*) and other polymer actuators (*18*) deform over broad temperature intervals of tens of degrees Celsius and therefore exhibit modest thermomechanical sensitivity, limiting the cyclic strain, usable actuation frequency, and mechanical output attainable at high frequencies. Furthermore, the heating and cooling rates depend on environmental and geometric factors, which generally constrain the actuation frequency, particularly when repeated actuation is required, such as in flight. Strategies have been proposed to accelerate this response, such as geometric miniaturization (reducing thermal mass and heat-transfer length scales) (*19*) and molecular engineering approaches (*20*, *21*). Despite these advances, the power densities delivered at high operating frequencies remain insufficient for high-performance robotic applications. For instance, reported light-driven flapping wing robots typically exhibit a lift-to-weight ratio far below unity (*22*), precluding self-sustained lift-off.

Achieving aerodynamic take-off in still air without external force assistance (*23*) or direct jet/mass-ejection propulsion (*24*, *25*) requires actuator materials that enable lightweight actuators while delivering sufficient power at the required operating frequency. For insect-scale flapping wing robots, previous studies suggest that a power density exceeding 200 $W \cdot kg^{-1}$ and an operating frequency on the order of $10^2$ Hz are typically required to generate sufficient lift to support their weight (*26–28*). For comparison, insect flight muscle exhibits power densities on the order of $10^2$ $W\,kg^{-1}$ (*29*, *30*). To date, only dielectric elastomers (*26*, *31–33*) have demonstrated such performance among soft actuators, whereas piezoelectric (*34–37*) and electromagnetic systems (*38*) have achieved comparable results in rigid configurations. Although some light-driven polymers exhibit active stresses above 10 MPa (*39*, *40*) and power density exceeding 200 $W\,kg^{-1}$ (*19*, *41–43*), they have yet to combine sufficiently high operating frequencies with the power density required for weight-supporting flight. Whether light-driven polymers can simultaneously meet these requirements to enable a take-off flight remains an open and compelling question in robotic materials research.

Here, we report the discovery of an LCE muscle exhibiting an abrupt thermomechanical transition, undergoing over 35% reversible deformation a sub-degree temperature window. This sharp transition arises from a smectic-mediated network conformational switching mechanism, which enables high-frequency actuation and high mechanical power density for milligram-scale flight. Under modulated light, a 5-mm-long fiber oscillates at frequencies up to 310 Hz with an angular range of 5.2°. When integrated with a wing, the actuator drives resonant flapping at 23 Hz under 13 mW laser excitation, producing peak-to-peak stroke and pitch amplitudes of 45° and 110°, respectively, and achieving a mean lift-to-weight ratio of 1.6. Spatial control of the excitation position further enables diverse wing-stroke patterns.

## Microflyer with low actuator mass-to-body ratio.

Power density in artificial muscles is a key constraint on achieving lift-to-weight ratios sufficient for sustained insect-scale flight. In existing microflyers, actuators typically occupy a dominant fraction of the system volume and mass, thereby imposing a higher performance threshold for take-off. This mass burden is reflected in actuator mass-to-body ratios (AMRs) of approximately 39-70% in piezoelectric flyers and 61-86% in dielectric-elastomer-based flyers, substantially higher than the minimum flight-muscle-to-body mass ratios (FMRs) of 12-16% reported in natural flying insects (*44*).

Figure 1A presents the concept of a lightweight, remotely driven, insect-scale LCE-based flapping-wing platform and a wing-pair architecture. To experimentally evaluate this concept, we fabricated a single-wing prototype comprising a 5-mm-long LCE fiber (0.39 mg) and a membrane wing (0.83 mg). The wing consists of a 100-μm-thick laser-cut carbon-fiber frame laminated to a 3-μm Mylar membrane with an integrated compliant hinge (Fig. 1B). This architecture follows established dielectric-elastomer microflyer designs (*26*), with fabrication details provided in Supplementary Note 1.2.

Notably, active photothermal deformation is confined to a sub-millimetre segment within the focused laser spot. The remainder of the fiber undergoes no active strain but serves as a passive structural component that transmits the localized deformation and influences the oscillatory response. The optically activated segment extends over approximately 0.6 mm along the fiber and has a mass of 0.05 mg, corresponding to an effective AMR of 3.8%. Compared with previously reported piezoelectric and dielectric-elastomer flyers, in which essentially the entire actuator participates in active deformation, this effective ratio is at least one order of magnitude lower than the reported AMRs and is also substantially below the minimum FMR observed in natural flying insects. The comparison is summarized in the inset of Fig. 1A, with the complete dataset provided in Table S1.

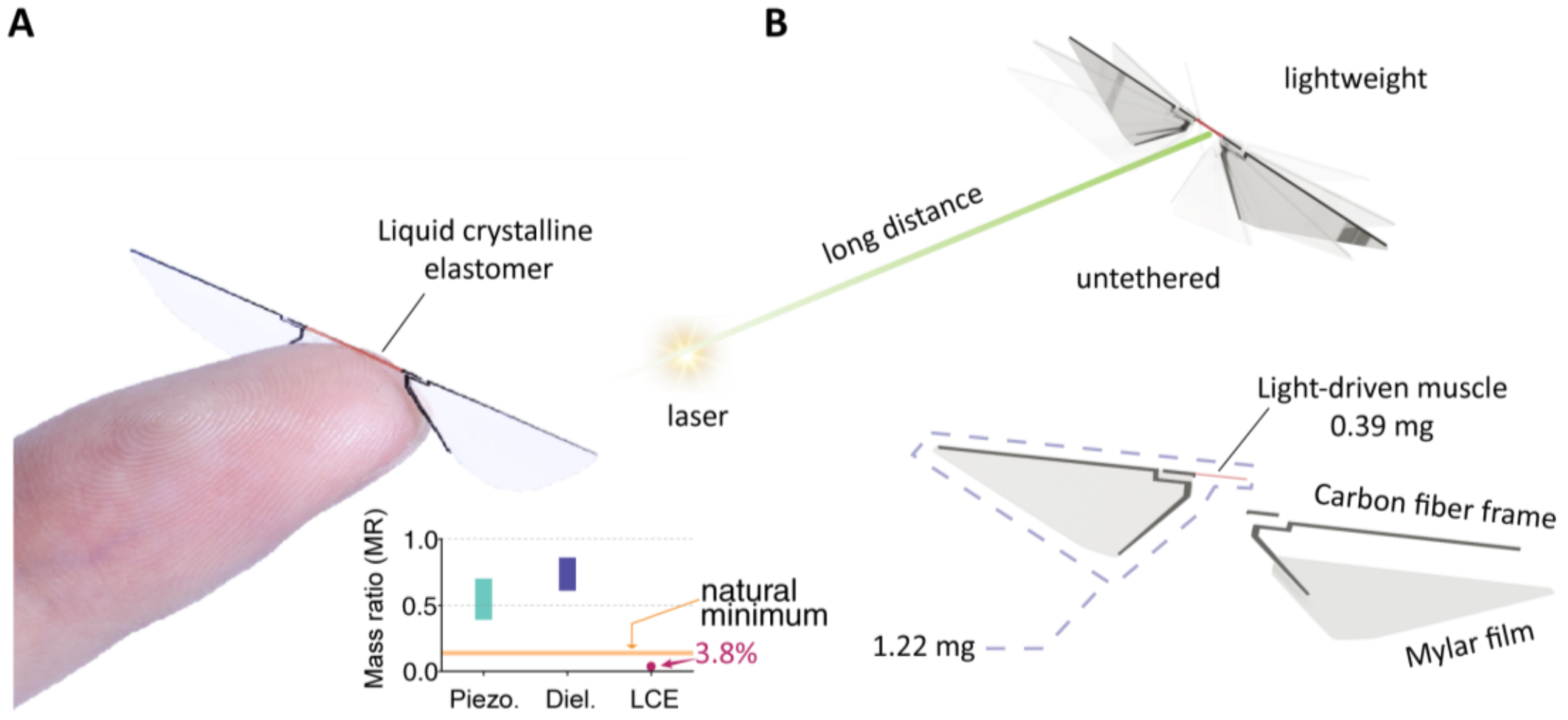

**Fig. 1. System concept.** (**A**) Photograph of the conceptual light-driven microflyer on top of a human finger. Inset: Comparison of actuator/muscle mass-to-body ratio (MR) between artificial and natural microflyers. (**B**) Top: Light-driven flight mechanism. Bottom: The laminated architecture of an LCE-wing hybrid structure.

## Abrupt thermomechanical transition.

Here, we report an LCE artificial muscle with an abrupt thermomechanical transition, characterized by a reversible strain change within a sub-degree temperature. The molecules used are shown in Fig. 2A. The LCE fibres were prepared by tube moulding using a modified two-step method (*45*, *46*).

Conventional LCEs generally exhibit gradual thermomechanical responses over broad temperature ranges (*13*). Consistent with this behavior, the RM257- and RM82-based LCE fibers showed continuous strain changes of 40-50% over temperature ranges of 60-70 °C (Fig. 2B). By contrast, we discovered that the RMH6B-based LCE fiber exhibited an exceptionally abrupt and reversible thermomechanical transition within a 0.3 °C window on both heating and cooling. The strain changed by ~42% on heating (86.3 to 86.6 °C) and by ~35% on cooling (84.0 to 83.7 °C) (Fig. 2, B and C). Reversible shape changes during both slow and rapid heating and cooling are shown in Movies S1 and S2. The peak thermomechanical sensitivity exceeded 180 % $°C^{-1}$, more than two orders of magnitude above the peak values for the RM257- and RM82-based LCEs (Fig. S5) and more than one order of magnitude above the highest value reported for LCEs (*20*, *47*, *48*). For further details, see Supplementary Note 1.3.

The damping characteristics of the material were quantified by the quality factor ($Q$), determined from the free-decay oscillations following the removal of external excitation (Fig. 2F). The RMH6B-based LCE has a high $Q$ of ~10.4, exceeding that of a standard silicone elastomer ($Q$ ~ 7.0) and substantially higher than that of the RM82-based LCE ($Q$ ~ 3.4), whereas the RM257-based LCE was effectively overdamped.

To enable remote optical actuation, light absorbers (DR1) were incorporated into the LCE fibers for localized photothermal heating. Focused laser irradiation generates an asymmetric temperature field across the fiber cross-section, thereby inducing an axial strain mismatch and bending the fiber toward the illuminated side (Fig. 2D). High-speed camera snapshots in Fig.

2E show the laser-driven oscillatory deflection of a 10-mm-long RMH6B-based fiber, which reaches a deflection angle of ~30° under only 9 mW laser excitation (beam power, 90 mW; chopped frequency, 80 Hz; duty cycle, 10%).

The combination of ultra-high thermomechanical sensitivity and low damping enables efficient excitable dynamics under light input. The RMH6B-based LCE fiber operates naturally in a resonant regime, with oscillation frequency governed by its geometry. As shown in Fig. 2G, reducing the fiber length from 15 to 5 mm increased the resonance frequency from 35 to 310 Hz, while the peak-to-peak angular deflection decreased from 78.6° to 5.2° (Movie S3). Frequency-domain measurements (Fig. 2H) further confirm sharply defined resonance peaks, indicating efficient energy transfer at resonance.

We quantify the mechanical power density of the RMH6B-based fiber during cyclic light-driven actuation using two complementary methods (*19*, *22*). The bending-oscillation analysis yielded a maximum instantaneous power density of 4.1 kW $kg^{-1}$, whereas the cyclic load-lifting analysis gave a power density of 2.3 kW $kg^{-1}$ (Supplementary Note 1.4). Both estimates exceed the values reported for insect flight muscle by approximately one order of magnitude and fall within the upper range reported for dielectric, piezoelectric actuators, and LCE actuators. Photomechanical stability was evaluated under repeated laser excitation, with the oscillation amplitude decreasing by ~17% after 100,000 cycles. This reduction is attributed to photobleaching of the absorptive dye rather than intrinsic material degradation, as the original actuation amplitude can be fully recovered by reintroducing absorbers into the material (Supplementary Note 1.5). Herein, high power density, low dissipation together with cyclic stability enable robust mechanical oscillation, providing the foundation for the aerodynamic lift generation demonstrated in the following section.

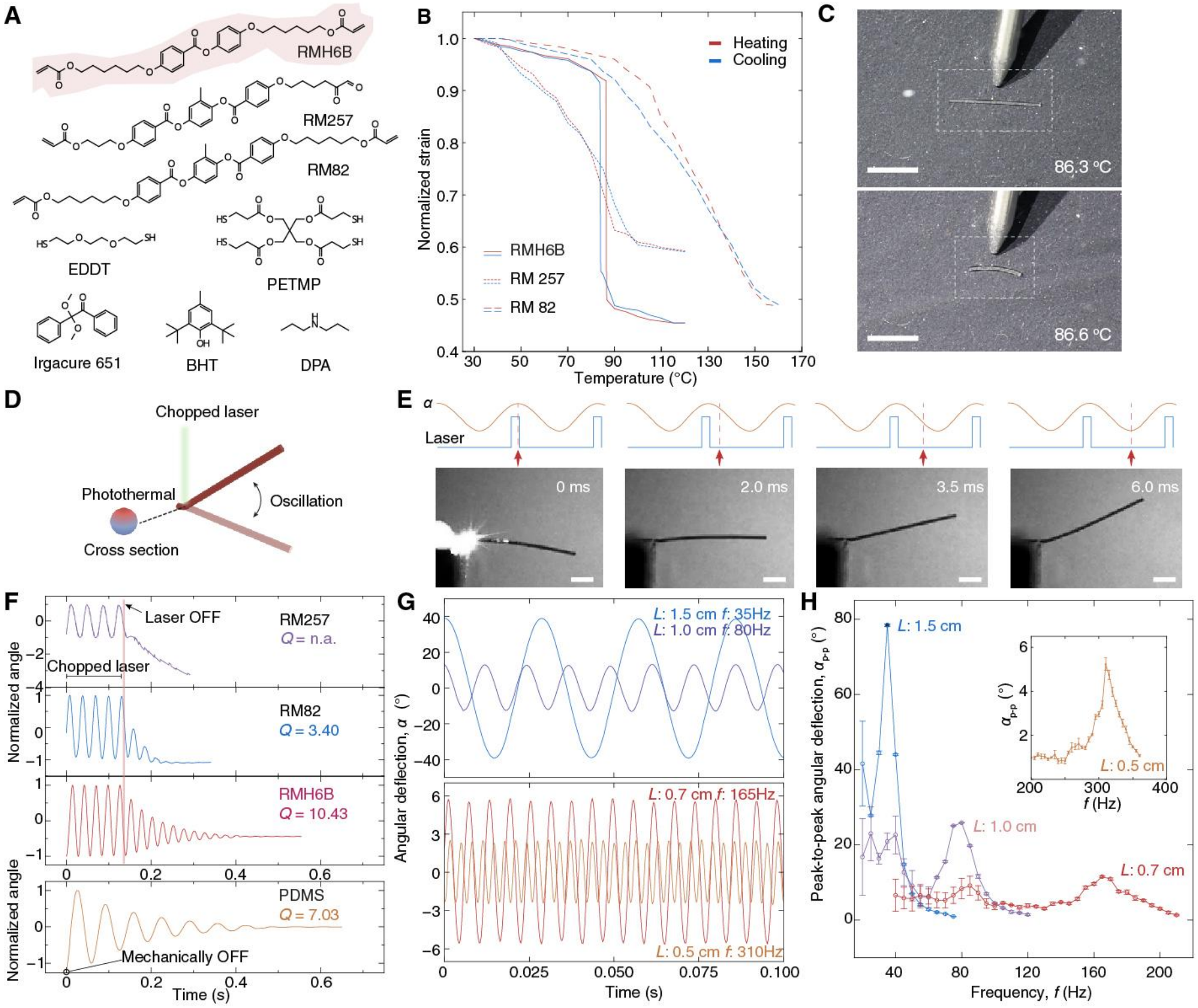

**Fig. 2. LCE muscle performance.** (A) Chemical structures of the compounds used for LCE synthesis. (B) Temperature-dependent strain responses of different LCEs during one heating-cooling cycle. (C) Photographs showing the abrupt thermally induced strain change during heating. Scale bars, 5 mm. (D) Schematic drawing of photothermal heating. (E) Representative snapshots of photothermally driven oscillation at 80 Hz under chopped laser illumination (10% duty cycle), with the corresponding angular deflection ($\alpha$) and laser modulation. Scale bars, 2 mm. (F) Free-decay responses and corresponding mechanical quality factors of abrupt LCE, common LCEs and silicone. (G) Light-driven oscillations of abrupt LCE fiber with different lengths. (H) Frequency-dependent peak-to-peak angular deflection of LCE fiber with different lengths. Data is shown as mean ± s.d. (n = 3 repeated measurements on the same sample).

## LCE-based flapping-wing prototype.

A lightweight beam balance is constructed with two arms of equal length, arranged horizontally about a central pivot. The rotating assembly is designed with its center of mass slightly below the pivot to stabilize the horizontal reference state. A load on one arm tilts the balance downward, whereas an upward force equal to the weight of the load restores horizontal equilibrium. Assuming negligible pivot friction, this state provides a visual reference for a lift-to-weight ratio of unity. The overall design is schematically illustrated in Fig. 3A, with construction details provided in Supplementary Note 2.1.

An LCE-wing hybrid is mounted on one arm of the balance. Under laser excitation (23 Hz, 10% duty cycle, 130 mW laser beam power), the LCE muscle drives periodic wing flapping, generating an upward aerodynamic force that returns the loaded arm at the horizontal position (the lift equivalent to the weight), as shown in Fig. 3B and Movie S4. For quantitative force measurements, the opposite arm is coupled to a force sensor, with the balance maintained in the horizontal position by calibrated counterbalancing (Supplementary Note 2.2). A representative time-resolved force signal is shown in Fig. 3C. The lift force ($F_l$) during flapping is obtained by averaging the oscillatory signal over successive 0.17 s intervals (7560 data points), yielding the temporal evolution of the interval-averaged lift, as shown in the upper inset. The lower inset shows a representative 0.17 s segment of the instantaneous force signal. The net lift ($F_n$) is defined as the mean value of $F_l$ over a 2 s window prior to cessation of optical excitation. Across 12 independent trials (Fig. 3D), the system produces a mean $F_n$ of 0.019 mN, corresponding to a lift-to-weight ratio of 1.6.

The flapping mechanism is schematically illustrated in Fig. 3E: photothermal bending and elastic recovery drive the wing stroke, while the compliant hinge allows the wing to reverse its pitch between half-strokes. This passive pitching sets the angle of attack as the wing sweeps through the air to generate lift. Flapping kinematics are extracted from high-speed imaging by tracking the instantaneous stroke and pitch angles over one oscillation cycle (Fig. 3F). The peak-to-peak amplitudes are ~45° for stroke and ~110° for pitch. The system also exhibits advanced wing pitching (i.e., pitch reversal precedes stroke reversal), a kinematic feature that has been shown to promote stronger leading-edge vortices and thereby enhance lift. This stroke-pitch coordination is consistent with that reported for dielectric-elastomer and piezoelectric microflyers. Representative snapshots of the flapping cycle are shown in Fig. 3G, with full motion provided in Movie S5.

During actuation, a focused laser beam (~0.6 mm spot size) is directed onto the laterally oriented LCE fiber, generating a spatially asymmetric photothermal gradient across the thickness. The direction and magnitude of this gradient depend sensitively on the relative position of the laser spot with respect to the fiber center. Fig. 3H shows the schematic drawing of different excitation schemes. As illustrated in Fig. 3I, shifting the laser excitation position results in distinct flapping patterns. Viewed from the side (Fig. 3J), clockwise stroke trajectories are observed when the laser spot is positioned on the right side of the fiber, whereas counterclockwise stroke emerges when the spot is shifted to the opposite side. Additional details of stroke diversity are provided in Supplementary Note 2.3.

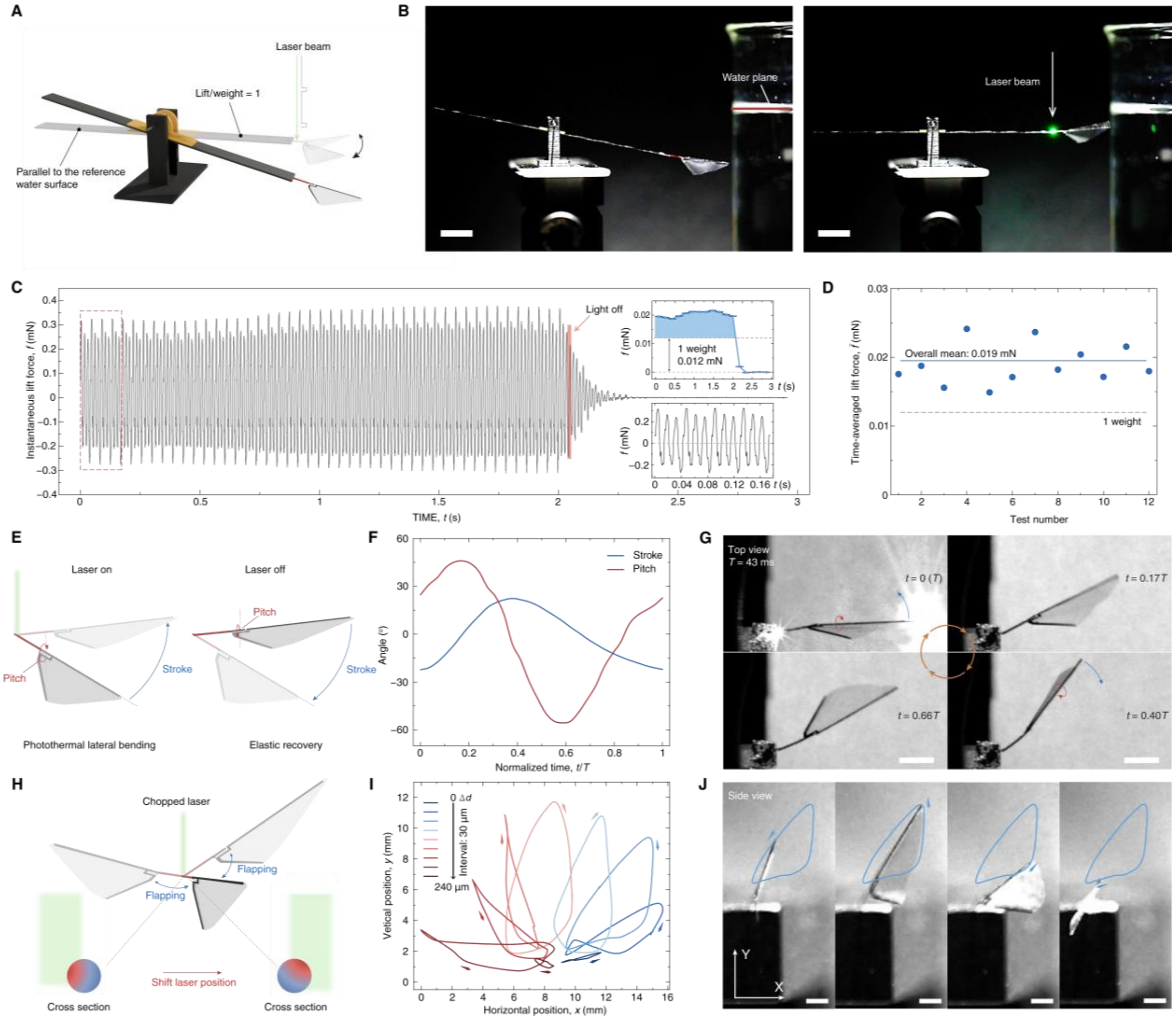

**Fig. 3. Light-induced flapping.** (A) Schematic of the lever-based balance for visual demonstration of weight-supporting flight. (B) Representative photographs before and during light-driven flapping, showing lever recovery to horizontal due to flapping-generated lift. Scale bars, 5mm. (C) Instantaneous lift during sustained flapping. Insets show 0.17 s interval-averaged lift and a representative 0.17 s instantaneous lift trace. (D) Mean lift measured over 12 repeated tests. (E) Schematic of wing kinematics during light-driven flapping. (F) Evolution of stroke and pitch angles over one flapping cycle. (G) Representative top-view snapshots over one flapping cycle. Scale bars, 5 mm. (H) Schematic of tuning the flapping trajectory by shifting the laser position. (I) Diverse flapping stroke patterns obtained by varying the laser excitation position. (J) Representative side-view snapshots of an asymmetric flapping stroke. Scale bars, 2 mm.

## Discussion

Looped wingtip trajectories, including elliptical and figure-eight patterns, are widely observed in insect flight (*49*). Together with rapid wing rotation near stroke reversal, this kinematics modulates unsteady force generation through rotational effects and wing-wake interactions (*50, 51*). Reproducing such motions in robotic flyers often requires additional actuators or mechanically coupled multi-degree-of-freedom mechanisms. In contrast, the spatial control of light excitation in the present system enables direct reconfiguration of flapping trajectories using a single actuator. As demonstrated in Fig. 3I, tuning the position of the laser spot produces diverse stroke patterns, providing a simple route toward multi-degree-of-freedom actuation.

A reversible strain change of ~35% within only ~0.3 °C is highly unusual for conventional LCEs, in which thermomechanical response generally evolves continuously over much broader temperature ranges. Long-standing theoretical models attribute such broadening to quenched random disorder introduced during network formation, including network heterogeneity and frozen-in internal stresses that produce spatial variations in local transition conditions (*52–54*). In LCEs, liquid-crystal order is coupled to the conformation of the polymer network. For the abrupt response LCE, on heating, the loss of smectic order allows the network to relax towards a contracted state with higher conformational entropy. On cooling, the recovery of smectic order favours axial extension. We propose that the abrupt thermomechanical response may arise from a cooperative transition mediated by elastic coupling within the network. Local strain changes could redistribute stress and promote the same transformation in neighbouring regions.

At an operating frequency of 35 Hz, the abrupt LCE delivers a peak power density of 4.1 kW $kg^{-1}$, representing one of the highest reported combinations of operating frequency and power density among LCE actuators, while requiring a time-averaged light power intake on the order of 10 mW. This low-power operation arises from two complementary material characteristics. First, the abrupt thermomechanical response converts small temperature modulations into large deformation, thereby supporting high mechanical output. This capability is particularly important at high operating frequencies, where the intrinsically low thermal diffusivity of polymers, typically on the order of $10^{-7}$ $m^2$ $s^{-1}$ (*55*, *56*), limits the attainable temperature modulation; in conventional LCEs, broad thermomechanical transitions further limit the deformation generated by such small temperature excursions. Details of theoretical explanation, see Supplementary Note 1.1. Second, the high $Q$ factor of the abrupt LCE indicates low mechanical loss, whereas conventional LCEs often exhibit substantial viscoelastic damping that attenuates cyclic motion. Together, these features enable sustained high-frequency actuation with minimal optical input, reducing power and thermal-management requirements and thereby facilitating future integration into miniaturized and autonomous light-driven robotic systems.

To conclude, we demonstrate that a liquid crystalline elastomer fiber based on RMH6B mesogen shows a reversible abrupt thermomechanical transition within a 0.3 °C temperature window. The material enables efficient photothermally driven flapping-wing motion at the milligram scale. The combination of high thermomechanical sensitivity (180% $°C^{-1}$) and low mechanical loss (Q ~ 10.4) allows the actuator-wing hybrid to achieve a mean lift-to-weight ratio of 1.6 under a power intake of only 13 mW. Spatially programmable light excitation further enables diverse stroke patterns, extending functional capabilities beyond those of conventional actuator systems constrained by limited degrees of freedom. These results provide a pathway toward fully untethered, light-powered microrobots with high-frequency operation, high energy efficiency, and ultra-low mass.

## Acknowledgments:

**Funding:** We gratefully acknowledge funding from the Research Council of Finland (Research Fellow, no. 340263; I-DEEP doctoral pilot, no. VN/3137/2024-OKM-4; Flagship PREIN, no. 368650; Academy Project, no. 375351) and support of the European Research Council (Starting Grant project ONLINE, No. 101076207).

**Author contributions:**

Conceptualization: F.L., H. Z.;

Methodology: F.L., H. Z. Q.Y., J.H., D.H., J.Y. B.Z., L.S. Y.B.;

Investigation: F.L., H.Z. Y.B., W.S.;

Visualization: F.L., H. Z. W.S.;

Funding acquisition: H. Z.;

Project administration: H.Z.;

Supervision: H.Z.;

Writing – original draft: F.L., H. Z.;

Writing – review & editing: F.L., H.Z, Y.B., W.S.

**Competing interests:** A patent application related to the fabrication of the abrupt-transition LCE reported in this work is in preparation, with F.L. and H.Z. as inventors. The authors declare no other competing interests.

**Data and materials availability:** All data are available in the main text or the supplementary materials.

## Supplementary Materials

Supplementary Notes 1 and 2

Supplementary Tables S1 to S3

Figs. S1 to S13

Movies S1 to S5

# Supplementary Materials for

# Abrupt thermomechanical transition enables light-driven muscle actuation for milligram-scale flight

F. Liu, et al.

**The PDF file includes:**

**Supplementary Notes 1 and 2**
**Supplementary Figures S1 to S13**
**Supplementary Tables S1 to S3**
**Captions for Movies**

**Other Supplementary Materials for this manuscript include the following:**

Movies S1 to S5

# Supplementary Note 1. Materials and photothermal actuation.

This Supplementary Note 1 provides details on photothermal actuation dynamics, sample preparation, flapping-wing prototype fabrication, and materials characterization. Note 1.1 first establishes a dynamic photothermal bending model for liquid crystal elastomer (LCE) fibers to reveal the key factors that govern the oscillation amplitude, i.e., the material thermomechanical sensitivity and the frequency-dependent thermal asymmetry across the fiber thickness. The former is an intrinsic material property, whereas the latter is governed by thermal diffusion and becomes attenuated at high modulation frequencies. Note 1.2 describes the preparation and fabrication procedures, together with the experimental methods used for subsequent characterization and light-driven actuation. Note 1.3 characterizes the thermomechanical response of the LCE fibers using temperature-dependent strain measurements. Notably, the RMH6B fiber exhibits a reversible, abrupt thermomechanical transition within only ~ 0.3 °C, with a peak thermomechanical sensitivity exceeding 180 % $°C^{-1}$. To evaluate the photothermal actuation performance of the RMH6B fiber, Note 1.4 quantifies its material-level power density using two complementary methods. The corresponding maximum instantaneous power densities are 4120 W $kg^{-1}$ in the bending oscillation mode (Table S2) and 2290 W $kg^{-1}$ in the contraction oscillation mode. These values enable quantitative benchmarking against existing artificial muscles for flight applications. Finally, Note 1.5 assesses the long-term actuation stability through cyclic photomechanical testing. After 100,000 photothermal actuation cycles, the RMH6B fiber retains 83.2% of its initial oscillation amplitude and fully recovers after re-dyeing, demonstrating robust cyclic durability and recoverability.

## 1.1 Dynamics of photothermal bending oscillation

Consider an LCE fiber undergoing asymmetric photothermal bending oscillation under periodically chopped laser illumination. As shown in Fig. S1, the laser-illuminated region is treated as the active segment, within which the asymmetric photothermal strain distribution generates an active curvature. The temperature field is assumed to vary predominantly across the fiber cross-section and is denoted as

$$T = T(z,t) \tag{S1}$$

where $z$ denotes the coordinate normal to the neutral axis of the fiber cross-section. Under chopped laser illumination with angular frequency

$$\omega = 2\pi f, \tag{S2}$$

the temperature response can be separated into a time-averaged component and an oscillatory component:

$$T(z,t) = \bar{T}(z) + \mathrm{Re}\left[\hat{T}_1(z,\omega)e^{i\omega t}\right]. \tag{S3}$$

Here, $\bar{T}(z)$ is the mean temperature distribution, and $\hat{T}_1(z,\omega)$ is the complex amplitude of the local temperature oscillation, including its phase lag relative to the illumination.

The axial thermal contraction strain of the LCE is treated as a temperature-dependent eigenstrain,

$$\varepsilon_{\mathrm{th}} = \varepsilon_{\mathrm{th}}(T). \tag{S4}$$

For a small oscillatory temperature perturbation around the local mean temperature $\bar{T}(z)$, the thermal strain can be linearized as

$$\varepsilon_{\mathrm{th}}[T(z,t)] \approx \varepsilon_{\mathrm{th}}[\bar{T}(z)] + \mathrm{Re}\left[\frac{d\varepsilon_{\mathrm{th}}}{dT}\,|_{\bar{T}(z)}\,\hat{T}_1(z,\omega)e^{i\omega t}\right]. \tag{S5}$$

Under the Euler-Bernoulli beam assumption, the axial strain across the fiber cross-section is

$$\varepsilon(z,t) = \varepsilon_0(t) + \kappa(t)z, \tag{S6}$$

where $\varepsilon_0(t)$ is the uniform axial strain and $\kappa(t)$ is the bending curvature. The elastic strain is

$$\varepsilon_{\mathrm{e}}(z,t) = \varepsilon_0(t) + \kappa(t)z - \varepsilon_{\mathrm{th}}[T(z,t)]. \tag{S7}$$

For a freely bending fiber, mechanical equilibrium requires zero net axial force and bending moment. For a symmetric cross-section, assuming a uniform elastic modulus, the moment balance yields

$$\kappa(t) \approx \frac{\int_A z\,\varepsilon_{\mathrm{th}}[T(z,t)]dA}{\int_A z^2\,dA}. \tag{S8}$$

Here, $A$ is the fiber cross-sectional area. This relation indicates that bending is governed by the first moment of the thermal-strain distribution. Substituting the linearized thermal strain into the curvature expression gives

$$\kappa(t) = \bar{\kappa} + \mathrm{Re}\left[\hat{\kappa}_1(\omega)e^{i\omega t}\right], \tag{S9}$$

where $\bar{\kappa}$ is the mean curvature and $\hat{\kappa}_1(\omega)$ is the complex amplitude of the oscillatory curvature. The latter can be written as

$$\hat{\kappa}_1(\omega) \approx \frac{\int_A z\left[\frac{d\varepsilon_{\mathrm{th}}}{dT}\,|_{\bar{T}(z)}\,\hat{T}_1(z,\omega)\right]dA}{\int_A z^2\,dA}. \tag{S10}$$

This relation links the thermomechanical sensitivity of the LCE and the oscillatory component of the temperature field to the oscillatory curvature response.

For clarity, we define the effective transverse temperature gradient as

$$\hat{\Gamma}_1(\omega) = \frac{\int_A z\,\hat{T}_1(z,\omega)dA}{\int_A z^2\,dA}. \tag{S11}$$

If the thermomechanical sensitivity is approximately uniform within the thermally active region, the active curvature amplitude reduces to

$$\kappa_1(\omega) \approx \left| \left(\frac{d\varepsilon_{\mathrm{th}}}{dT}\right)_{\mathrm{eff}} \hat{\Gamma}_1(\omega) \right|. \tag{S12}$$

Here, $(\mathrm{d}\varepsilon_{\mathrm{th}}/\mathrm{d}T)_{\mathrm{eff}}$ represents the material factor that converts a temperature oscillation into a contraction-strain oscillation, whereas $\hat{\Gamma}_1(\omega)$ quantifies the thermal asymmetry across the fiber cross-section that drives bending at a given modulation frequency.

The frequency dependence of $\hat{\Gamma}_1(\omega)$ is governed by heat diffusion. The characteristic timescale $\tau_{\mathrm{th}}$ describes the effective thermal response time for the build-up and relaxation of this cross-sectional thermal asymmetry. For a diffusive thermal mode with characteristic transverse length scale $h$

$$\tau_{\mathrm{th}} \sim C\frac{h^2}{\alpha} = C\frac{\rho c_p h^2}{k}, \tag{S13}$$

where $\alpha = k/(\rho c_{\mathrm{p}})$ is the thermal diffusivity, $k$ is the thermal conductivity, $\rho$ is the density, $c_{\mathrm{p}}$ is the specific heat capacity, and $C$ is a dimensionless prefactor determined by the geometry and thermal boundary conditions.

In a reduced-order description, the frequency response of the bending-relevant thermal asymmetry can be approximated as a first-order low-pass thermal response,

$$\left| \hat{\Gamma}_1(\omega) \right| \approx \frac{\Gamma_{qs}}{\sqrt{1 + (\omega\tau_{\mathrm{th}})^2}}, \tag{S14}$$

where $\Gamma_{\mathrm{qs}}$ is the quasi-static thermal asymmetry at sufficiently low frequency. When $\omega\tau_{\mathrm{th}} \ll 1$, the temperature asymmetry can closely follow the chopped illumination. When $\omega\tau_{\mathrm{th}} \gg 1$, it cannot fully build up during the light-on period or fully relax during the light-off period, leading to reduced amplitude and phase lag.

Polymeric LCEs have intrinsically low thermal conductivity, typically on the order of $10^{-1}$ W $m^{-1}$ $K^{-1}$, giving a low thermal diffusivity on the order of $10^{-7}$ $m^2$ $s^{-1}$ (*55, 56*). This increases $\tau_{\mathrm{th}}$, lowers the thermal response bandwidth, and attenuates $| \hat{\Gamma}_1(\omega) |$ at high modulation frequencies.

Combining Eqs. S12 and S14 gives

$$\kappa_1(\omega) \approx \left| \left(\frac{d\varepsilon_{\mathrm{th}}}{dT}\right)_{\mathrm{eff}} \right| \frac{\Gamma_{qs}}{\sqrt{1 + (\omega\tau_{\mathrm{th}})^2}}. \tag{S15}$$

This relation reveals that the active curvature amplitude is governed by two factors: the thermomechanical sensitivity and the frequency-dependent thermal asymmetry established across the active fiber segment. At high modulation frequencies, incomplete relaxation of the thermal asymmetry leads to thermal carryover between cycles, so the active segment oscillates around a biased thermal state rather than between fully relaxed cold and heated states. This thermal carryover contributes to the attenuation and phase lag of the oscillatory thermal-asymmetry component $\hat{\Gamma}_1(\omega)$ (Eq. S14).

For a fixed fiber-load geometry and mechanical mode, the oscillation amplitude scales approximately with the active-curvature amplitude. Therefore, enhancing thermomechanical sensitivity provides an effective material-level strategy for high-frequency photothermal actuation, enabling even an attenuated temperature oscillation to generate sufficient thermal-strain mismatch and active curvature to sustain a large oscillation amplitude.

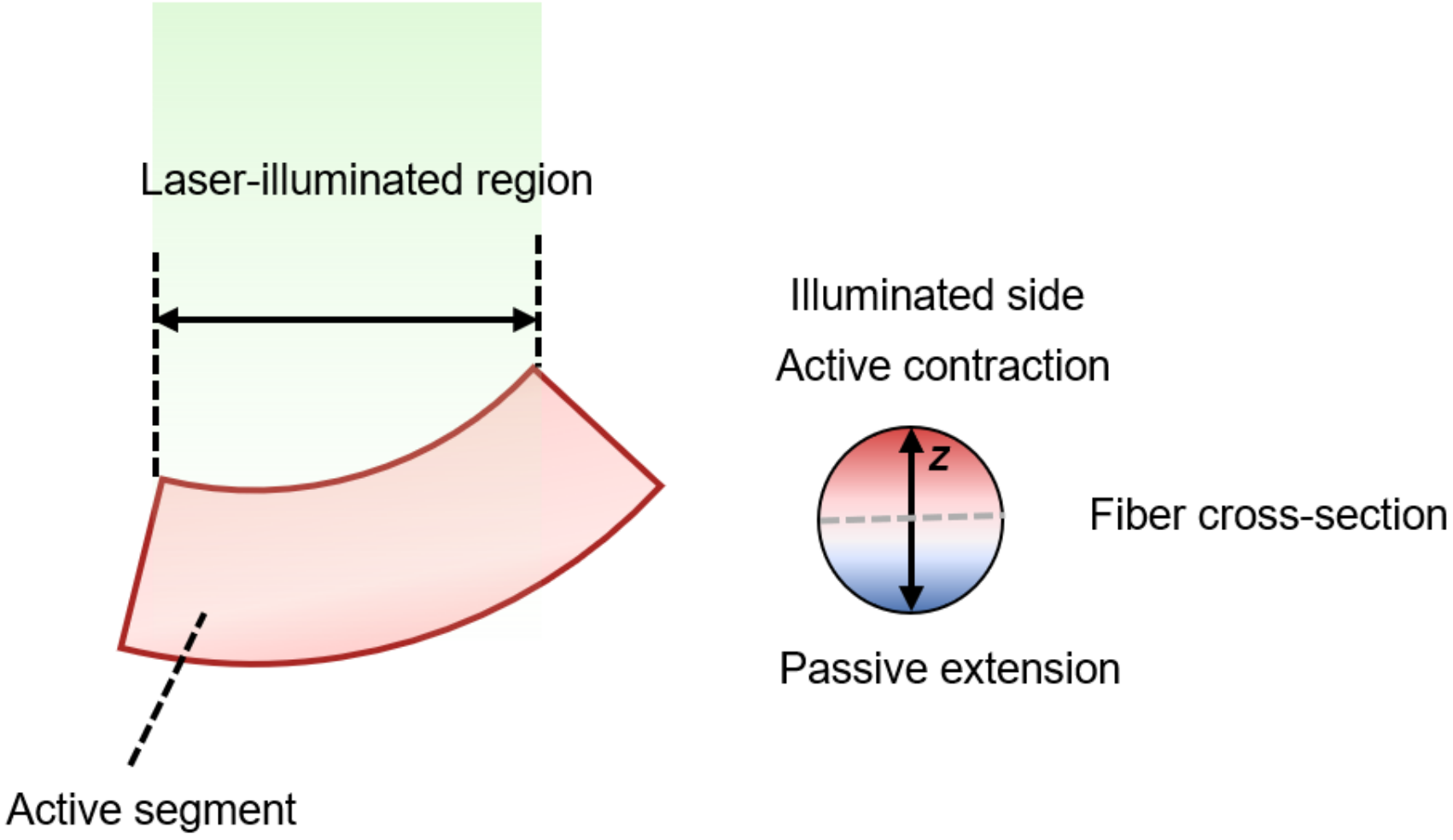

**Fig. S1. Schematic illustration of the asymmetric photothermal bending model for the active LCE segment.** One-sided laser illumination induces a transverse thermal asymmetry across the fiber cross-section, resulting in differential thermal strain and bending.

## 1.2 Materials, fabrication, and experimental methods.

### Materials.

ST06512 (4-(6-(acryloyloxy)hexyloxy)phenyl 4-(6-(acryloyloxy)hexyloxy)benzoate, denoted RMH6B in this study), RM257 (1,4-bis[4-(3-acryloyloxypropyloxy)benzoyloxy]-2-methylbenzene), and RM82 (1,4-bis[4-(6-acryloyloxyhexyloxy)benzoyloxy]-2-methylbenzene) were purchased from SYNTHON Chemicals. PETMP (pentaerythritol tetrakis(3-mercaptopropionate)), EDDT (2,2′-(ethylenedioxy)diethanethiol), I-651 (2,2-dimethoxy-2-phenylacetophenone), BHT (2,6-di-tert-butyl-4-methylphenol), and Disperse Red 1 (DR1) were purchased from Sigma-Aldrich. DPA (dipropylamine) was purchased from TCI. Silicone tubing was purchased from Taizhou Chunshi New Materials Co., Ltd. SYLGARD™ 184 Silicone Elastomer Kit was purchased from Dow. All materials were used as received.

### Fabrication of the flapping wing robot.

The flapping wing consisted of a carbon fiber frame and a Mylar film membrane. The frame was patterned from a 100 μm-thick carbon fiber sheet using a laser cutter (LaserPecker LP4). The wing membrane was prepared from a 3 μm-thick Mylar film (SpectroMembrane, Chemplex) and precut to match the frame geometry. One side of the carbon fiber frame was then lightly wetted with cyanoacrylate adhesive (Loctite 406), restricting the adhesive to the frame contact regions to minimize added mass and avoid stiffening the free membrane hinge region. The adhesive-coated frame was then carefully aligned with the Mylar membrane and allowed to be cured at room temperature. The LCE fiber was subsequently attached to the designed anchoring region of the carbon fiber frame using the same adhesive, enabling light-induced bending of the fiber to drive the bonded fiber-frame assembly into flapping motion. The layered configuration of the LCE-wing hybrid is shown in Fig. S2.

### Characterization.

For reproducibility, all samples were annealed at 160 °C for 2 min and then allowed to cool naturally before testing to erase their thermal history. The molecular alignment of the samples was examined by polarized optical microscopy (Zeiss Axio Imager). For temperature-dependent strain measurements, the samples were immersed in an oil bath, where the temperature was adjusted to achieve a heating rate of ~2 °C $min^{-1}$, followed by natural cooling. During this process, the sample length and the local temperature (measured by a digital thermometer, Testo 108, placed adjacent to the fiber) were recorded in real time using a camera (Canon EOS 60D). For measurements at controlled heating and cooling rates of 10, 20, and 30 °C $min^{-1}$, the samples were placed on a temperature-controlled stage (Linkam THMS600) and observed using polarized optical microscopy (Zeiss Axio Imager). The oscillatory behavior of the samples was recorded using a high-speed camera (Photron FASTCAM Mini AX100). The sample tip was tracked using Tracker software to extract the oscillation frequency and amplitude, while the deflection angle was measured directly from the videos using the camera-supplied PFV4 software.

### Stimuli sources.

A collimated beam generated by a continuous-wave solid-state laser (ROITHNER, 2 W, 532 nm) was modulated by an optical chopper equipped with an adjustable-duty-cycle blade (MC1F10A) and then directed onto the LCE fibers to induce deformation.

| Category | Species/System | Active component | FMR / AMR | Ref. |
| --- | --- | --- | --- | --- |
| Biological | Bees/Wasps | Flight muscle | 0.179-0.46 | (*57*, *58*) |
| Biological | Flies | Flight muscle | 0.136-0.597 | (*59*) |
| Biological | Butterflies/Moths | Flight muscle | 0.138-0.50 | (*58*, *60–63*) |
| Biological | Grasshoppers | Flight muscle | 0.15-0.19 | (*64*) |
| Biological | Bugs | Flight muscle | 0.117-0.22 | (*65*, *66*) |
| Biological | Dragonflies/Damselflies | Flight muscle | 0.116-0.63 | (*58*, *67*) |
| Artificial | Robobee | Piezoelectric actuator | 0.625 | (*34*) |
| Artificial | Four wings | Piezoelectric actuator | 0.699 | (*68*) |
| Artificial | Bee+ | Piezoelectric actuator | 0.589 | (*69*) |
| Artificial | - | Piezoelectric actuator | 0.667 | (*70*) |
| Artificial | - | Piezoelectric actuator | 0.387 | (*71*) |
| Artificial | - | Dielectric elastomer actuator | 0.611 | (*33*) |
| Artificial | - | Dielectric elastomer actuator | 0.645 | (*26*) |
| Artificial | - | Dielectric elastomer actuator | 0.856 | (*31*) |
| Artificial | - | Liquid crystal elastomer actuator | **0.038** | **This work** |

**Table S1. Comparison of flight muscle and actuator mass ratios in flying insects and insect-scale flapping-wing robots.** For flying insects, the flight muscle ratio (FMR) is defined as the ratio of flight muscle mass to total body mass: $\text{FMR} = \frac{m_{\text{flight muscle}}}{m_{\text{body}}}$. For insect-scale flapping-wing robots, the actuator mass ratio (AMR) is defined analogously as the actuator mass relative to the total robot mass: $\text{AMR} = \frac{m_{\text{actuator}}}{m_{\text{robot}}}$.

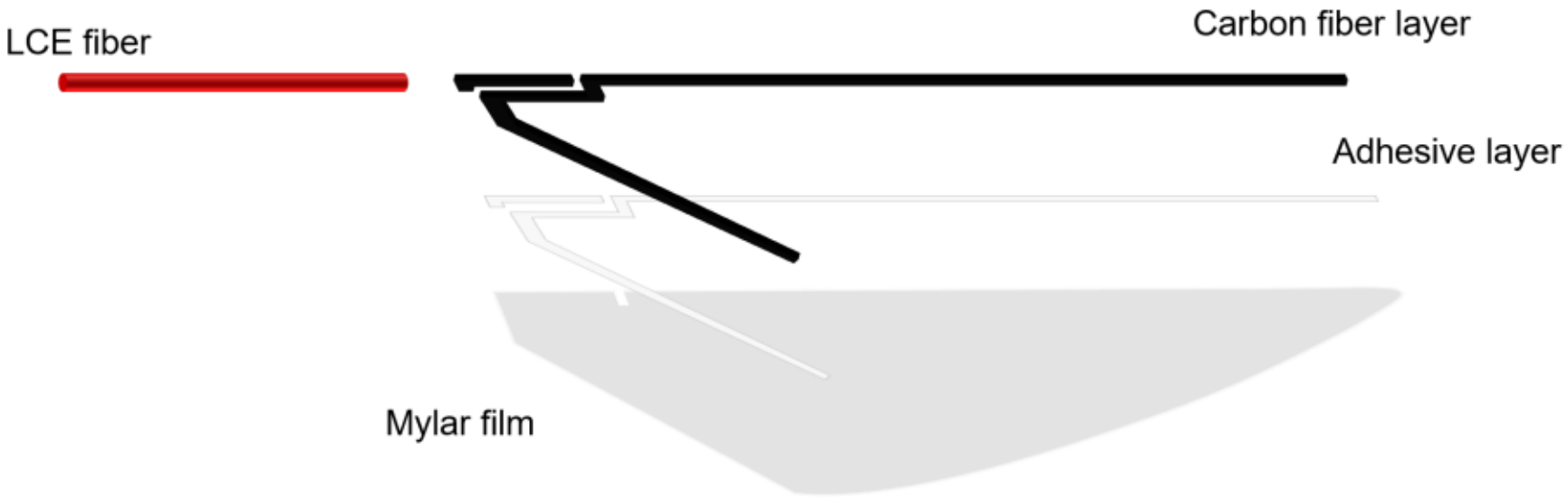

**Fig. S2. Schematic illustration of the LCE-based flapping-wing robot.** An exploded view of the multilayer wing structure, consisting of an LCE fiber actuator, a carbon fiber frame layer, an adhesive layer, and a Mylar wing membrane.

## 1.3 Thermomechanical and structural characterization.

### (1) Polarized optical microscopy of monodomain LCE fibers.

We first examined the mesogen alignment of the monodomain LCE fibers under crossed polarized microscope. As shown in Fig. S3, the fibers all exhibited uniform birefringence along the fiber axis and pronounced brightness variation upon sample rotation in respect to the analyzer, indicating good axial molecular alignment.

### (2) Thermomechanical strain measurements in an oil bath for macroscopic samples.

We then measured the temperature-dependent strain response of the LCE fibers using an oil-bath setup (Fig. S4). The fibers were heated at ~2 °C $min^{-1}$ and then naturally cooled average rate, ~0.7 °C $min^{-1}$). This setup provided uniform thermal contact around the fiber, enabling reliable characterization of its intrinsic thermomechanical response.

As shown in Fig. S5, RMH6B fiber exhibited an exceptionally sharp strain response during both heating and cooling, with peak thermomechanical sensitivities of 207.8% $°C^{-1}$ and 180.7% $°C^{-1}$, respectively. In contrast, RM257 and RM82 fiber showed much more gradual responses, with peak sensitivities of 1.5% $°C^{-1}$ and 1.4% $°C^{-1}$ for RM257, and 1.2% $°C^{-1}$ and 0.9% $°C^{-1}$ for RM82 during heating and cooling, respectively. These results demonstrate the unusually high thermomechanical strain sensitivity of RMH6B fiber.

### (3) Thermomechanical strain measurements for microscopic samples.

To further examine the rate dependence of the abrupt thermomechanical transition, rapid heating and cooling measurements were performed on microscopic fiber samples using a temperature-controlled stage (Fig. S6) under an optical microscope (Zeiss Axio Imager). The transition interval, $\Delta T$, was determined from the measured transition duration and the corresponding heating or cooling rate. As shown in Movie S2 and Fig. S7, the thermomechanical response of RMH6B involved an abrupt transition rather than a gradual change.

At heating and cooling rates of 10 and 20 °C $min^{-1}$, the transition interval, $\Delta T$, remained below 0.5 °C. When the rate was increased to 30 °C $min^{-1}$, the apparent $\Delta T$ increased to 1-1.5 °C. This broadened temperature window measured in the same sample is likely due to thermal lag and temperature gradients within the heating substrate and LCE fiber interface during rapid temperature changes.

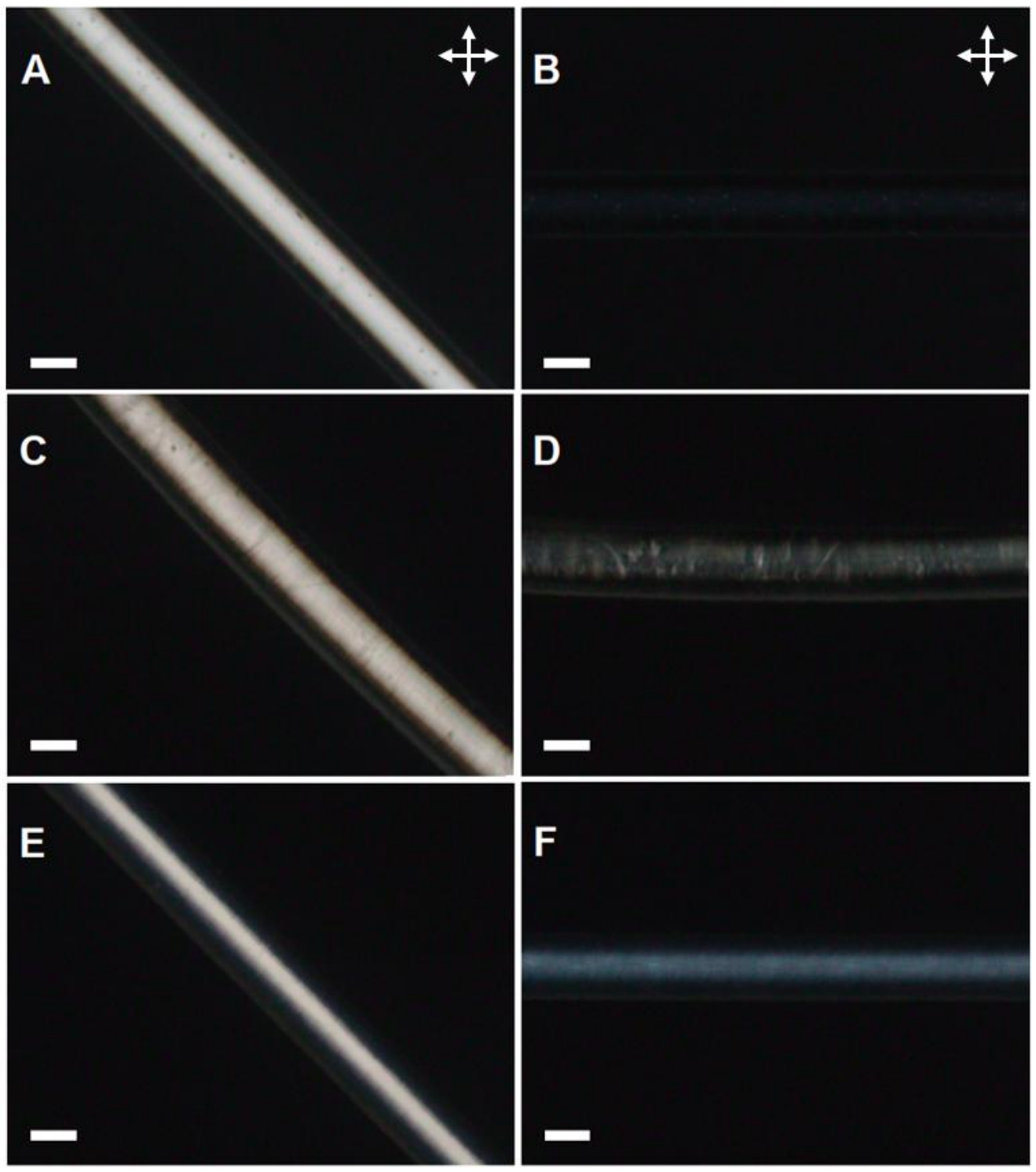

**Fig. S3. Polarized optical microscopy characterization of LCE fibers.** (A, B) RMH6B, (C, D) RM257, and (E, F) RM82 based LCE fibers observed under crossed polarizers. A, C, and E show the initial states, while B, D, and F show the corresponding fibers after a 45° rotation. Scale bars: 200 μm.

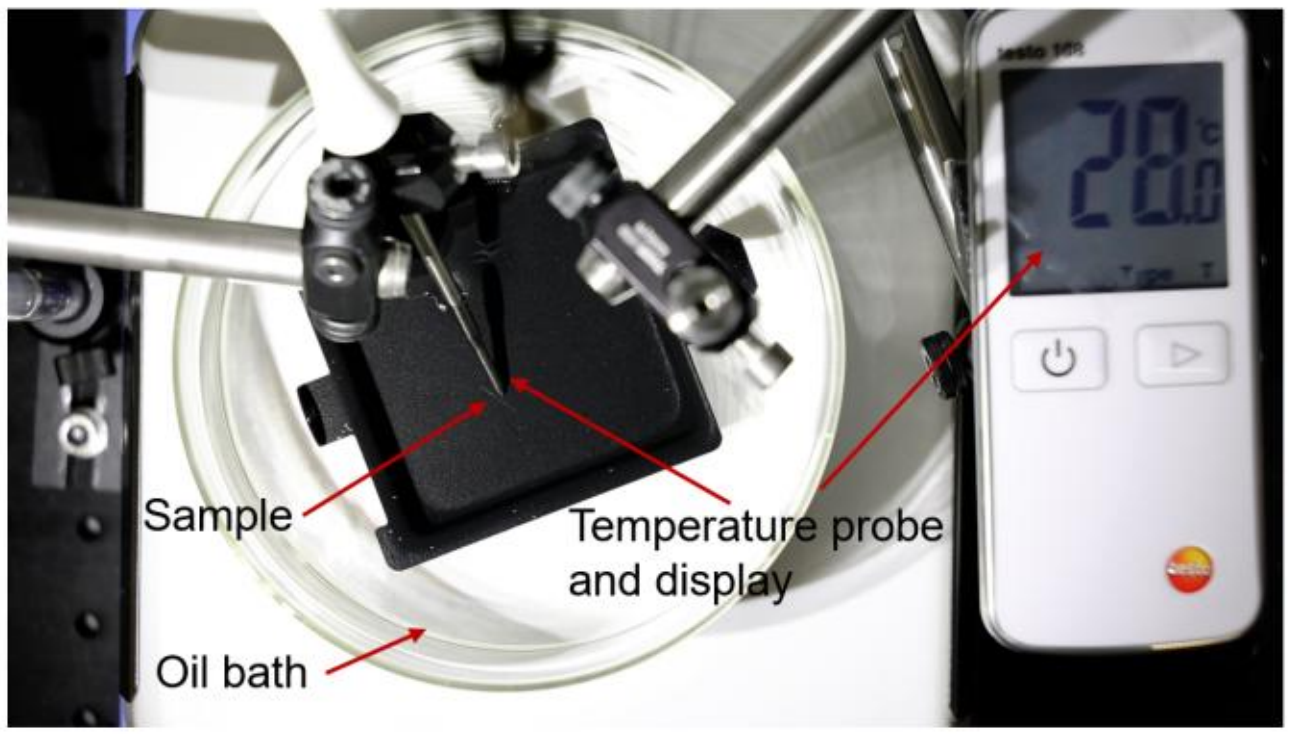

**Fig. S4. Experimental setup for temperature-dependent strain measurements in an oil bath.** The LCE fiber was immersed in the oil bath, and the bath temperature was monitored using a temperature probe placed a few millimeters away from the sample.

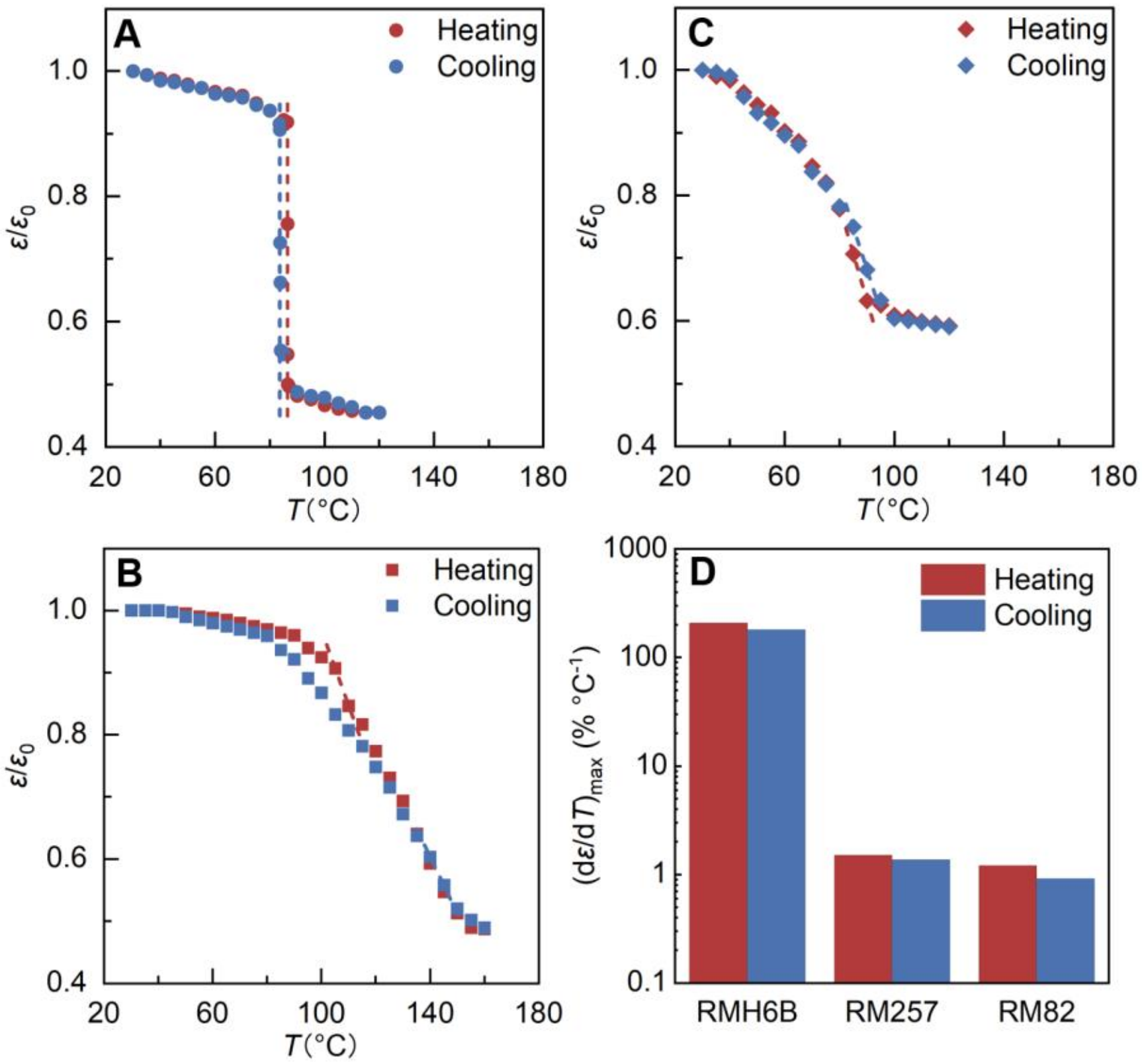

**Fig. S5. Thermomechanical sensitivity characterization of LCE fibers**. (A-C) Temperature-dependent strain of RMH6B, RM257, and RM82 fiber, respectively, measured in an oil bath during heating and cooling. In each panel, the dashed line marks the slope corresponding to the maximum thermomechanical sensitivity. (D) Comparison of the maximum thermomechanical sensitivity, $(d\varepsilon/dT)_{max}$, extracted from the temperature-dependent strain curves during heating and cooling for the three LCE fibers.

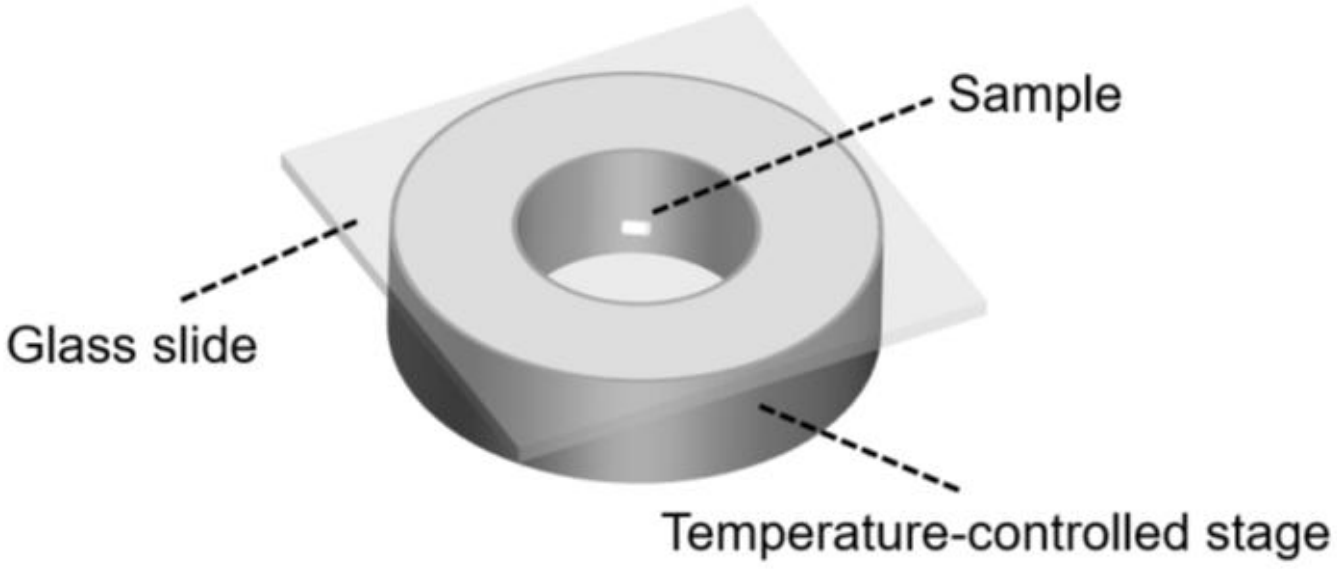

**Fig. S6. Experimental setup for thermal deformation under rapid temperature changes.** The RMH6B fiber was placed on a glass slide mounted on a temperature-controlled stage, allowing optical observation of the abrupt thermomechanical transition during controlled heating and cooling.

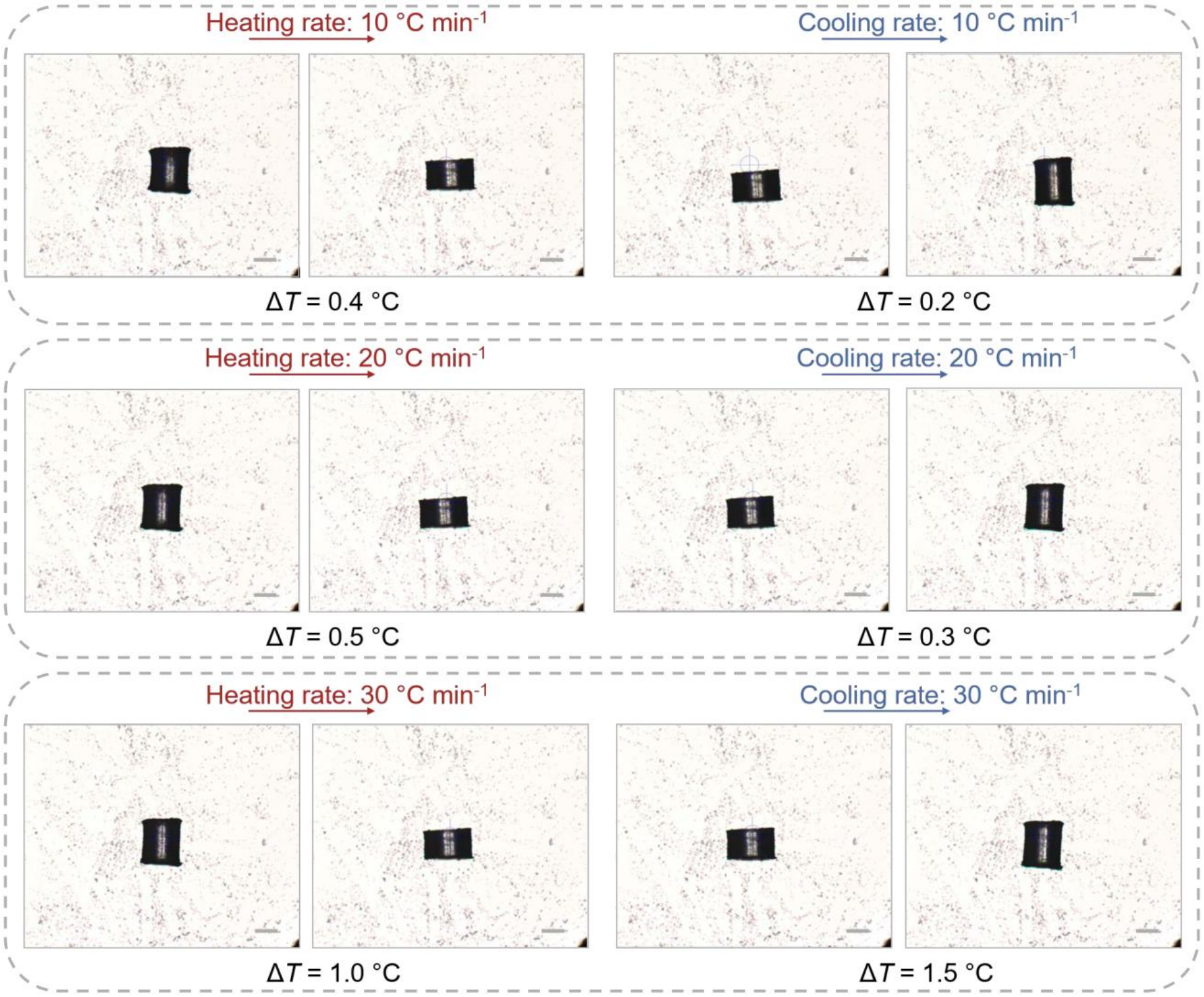

**Fig. S7. Optical microscopy observation of the abrupt thermomechanical transition.** Representative images before and after the abrupt deformation during programmed heating and cooling at 10, 20, and 30 °C $min^{-1}$ on a temperature-controlled stage. $\Delta T$ denotes the temperature interval of the abrupt deformation. Scale bars: 200 μm.

## 1.4 Power density calculation.

DR1 dye was introduced into the LCE fibers via diffusion to enable remote photothermal actuation. Chopped laser illumination was generated by modulating a continuous-wave laser beam (532 nm, 2 W, ROITHNER) with an adjustable-duty-cycle optical chopper (MC1F10A, duty cycle set to 10%), inducing tunable photothermal oscillation of the fibers.

To estimate the material-level power density of the light-driven LCE fiber under chopped-light excitation, two complementary methods were used. The first method was applied to the asymmetric photothermal bending oscillation mode, in which the non-illuminated fiber segment was treated as a driven load and the output power was estimated from the time-dependent kinetic energy of this oscillating segment. This kinetic-energy-based estimation follows the approach reported in Ref. (*22*) for evaluating the power output of oscillatory soft actuators. The second method was applied to the photothermal contraction mode, in which the illuminated LCE fiber segment was treated as an active artificial muscle lifting an external hanging load, and the output power density was estimated from the mechanical work generated during contraction. This load-lifting method has been widely used to characterize the power density of artificial muscles and polymer actuators (*19*).

### (1) Calculation of power density for bending oscillation mode.

In the bending oscillation mode, top-side chopped laser illumination generated asymmetric photothermal heating across the fiber, inducing vertical bending oscillation. For simplicity, the non-illuminated portion of the LCE fiber was approximated as a cantilever-like driven load oscillating about the illuminated active segment. Considering an LCE fiber with density $\rho$ and diameter $d$, the illuminated active segment and the non-illuminated driven load are described by lengths $L_{\text{active}}$ and $L_{\text{load}}$, respectively, while $m_{\text{active}}$ denotes the mass of the active segment.

The rotational inertia of the driven load with respect to the active segment is,

$$I_{load} = \int_0^{L_{load}} \rho\pi(\frac{d}{2})^2 l^2 dl = \frac{1}{12}\rho\pi d^2 L_{load}^3 \tag{S19}$$

The angular displacement is expressed as

$$\theta(t) = Asin(\omega t) \tag{S20}$$

where $A$ is the angular amplitude and $\omega$ is the angular frequency. The corresponding angular velocity is

$$\dot{\theta}(t) = Awcos(\omega t) \tag{S21}$$

The instantaneous kinetic energy of the driven load is therefore

$$E_k(t) = \frac{1}{2} I_{load} \dot{\theta}^2(t) \tag{S22}$$

The instantaneous output power associated with the kinetic energy variation of the driven load is calculated as

$$P(t) = \frac{dE_k(t)}{dt} = -\frac{1}{2} I_{\text{load}} A^2 \omega^3 \sin(2\omega t) \tag{S23}$$

The maximum instantaneous output power is given by

$$P_{\text{max}} = max \mid P(t) \mid = \frac{1}{24}\rho\pi d^2 A^2 \omega^3 L_{\text{load}}^3 \tag{S24}$$

The maximum instantaneous output power density is then obtained by normalizing the maximum instantaneous output power by the active mass:

$$P_{m,max} = \frac{P_{\text{max}}}{m_{active}} = \frac{1}{24}\frac{\rho\pi d^2 A^2 \omega^3 L_{\text{load}}^3}{m_{active}} \tag{S25}$$

The root mean square (RMS) output power over one oscillation period and the corresponding mass-normalized RMS output power density are given by

$$P_{RMS} = \sqrt{\frac{1}{T}\int_0^T P^2(t)dt} = \frac{1}{\sqrt{2}} P_{\text{max}} \tag{S26}$$

$$P_{m,RMS} = \frac{P_{RMS}}{m_{active}} = \frac{1}{\sqrt{2}} P_{m,max} \tag{S27}$$

In the bending oscillation mode, the calculated power density depends on the measured oscillation frequency, angular amplitude, driven-load length, and active fiber mass. As summarized in Table S2, decreasing the driven-load length from 14.4 to 4.4 mm increased the oscillation frequency from 35 to 310 Hz, while the angular amplitude decreased from 39.2° to 2.6°. The driven-load length affects both the moment of inertia and the natural frequency of the fiber. The corresponding maximum instantaneous output power density ranged from 360 to 4120 W $kg^{-1}$. The pronounced decrease in angular amplitude at higher frequencies arises from the attenuation of the oscillatory temperature asymmetry across the fiber. Although the fiber diameter was kept constant in these experiments, reducing it could shorten the thermal diffusion time and further improve high-frequency actuation.

**(2) Calculation of power density for contraction oscillation mode.**

In the contraction oscillation mode, the vertically suspended LCE fiber was laterally illuminated by a chopped laser beam. The hanging load suppressed bending, and heat diffusion across the fiber thickness led to contraction-dominated vertical oscillation. The illuminated LCE fiber segment was treated as the active muscle driving an external hanging load. Considering an LCE fiber with density $\rho$, diameter $d$, and cross-sectional area $S_{\mathrm{c}}$, the external hanging load is denoted as $m_{\mathrm{load}}$. The applied stress is therefore

$$\sigma = \frac{m_{\mathrm{load}} g}{S_{\mathrm{c}}} = \frac{m_{\mathrm{load}} g}{\pi d^2/4} \tag{S28}$$

The actuation power density is estimated as

$$P = \frac{\sigma \varepsilon}{\rho \tau} = \frac{4 m_{\mathrm{load}} g \varepsilon}{\pi d^2 \rho \tau} \tag{S29}$$

where $\varepsilon$ is the actuation strain, $\tau$ is the characteristic time required to lift the load.

Using the measured parameters from the contraction oscillation test of the RMH6B fiber (Fig. S8), including a hanging load of 6.863 g, a fiber diameter of 0.30 mm, an actuation strain of 0.27, and a characteristic contraction time of 0.1 s, with the density taken as 1.2 g $cm^{-3}$, the maximum actuation power density of the contraction oscillation is estimated to be 2290 W/kg. This power-density estimate reflects the axial mechanical power generated by the illuminated LCE fiber against an external load, normalized by the active fiber mass, and is governed by the effective light-induced axial stress, actual contraction strain, and characteristic contraction time.

Taken together, these two complementary methods provide an order-of-magnitude estimate of the material-level power density of the LCE fiber under chopped-light excitation, allowing comparison with other actuators. Wing-level performance will be evaluated separately through the measured flapping frequency, amplitude, and lift output.

| Sample | Fiber length (mm) | Frequency (Hz) | Amplitude (º) | Maximum instantaneous output power density (W/kg) |
| --- | --- | --- | --- | --- |
| RMH6B fiber | 15 | 35 | 39.2 | 4120 |
| | 10 | 80 | 12.9 | 1480 |
| | 7 | 165 | 5.8 | 830 |
| | 5 | 310 | 2.6 | 360 |

**Table S2. Oscillation parameters and calculated maximum instantaneous output power density of the RMH6B fiber in the bending oscillation mode.** Fiber diameter: 0.30 mm; density: 1.2 g $cm^{-3}$; $m_{active}$: ~0.05mg; $L_{active}$: ~0.6mm.

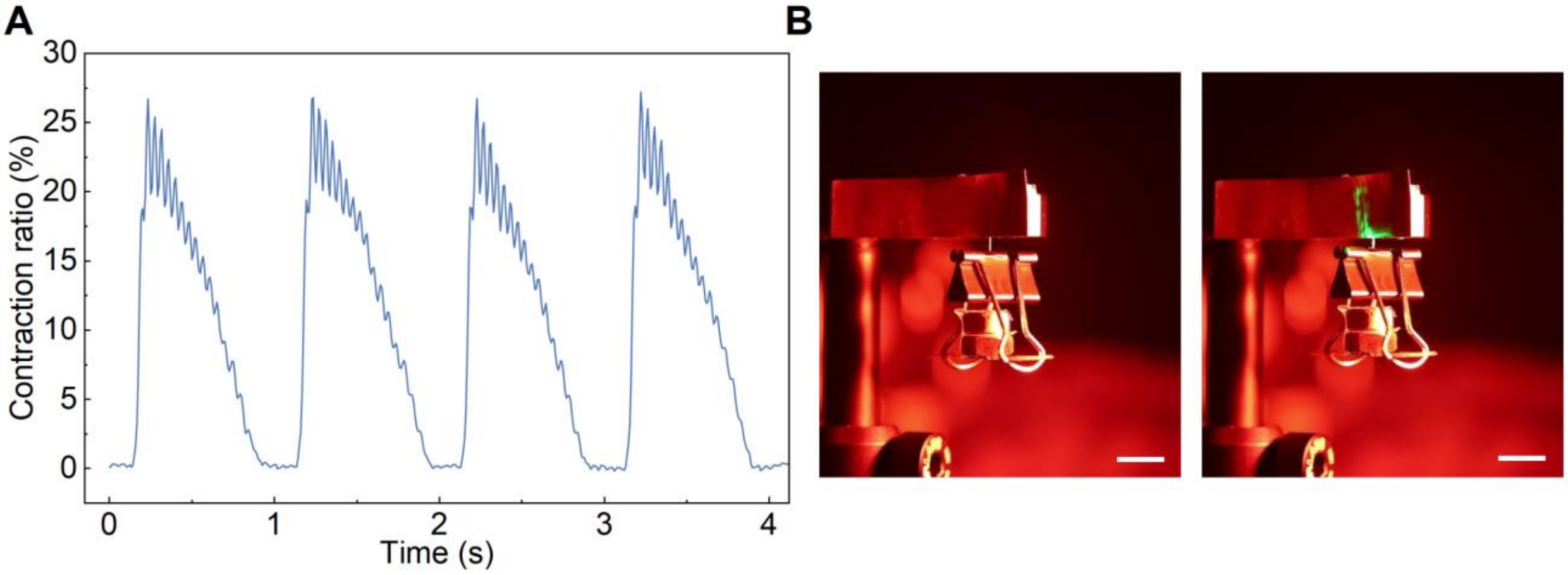

**Fig. S8. Contraction oscillation of the RMH6B fiber used for output power density calculation.** (A) Time-dependent contraction ratio of the fiber under chopped light illumination (power, 920 mW; spot area, 0.138 $cm^2$) at 1 Hz with a 10% duty cycle. (B) Optical images showing the initial and fully contracted states of the LCE fiber under light irradiation. Scale bars: 1 cm.

## 1.5 Cyclic actuation analysis.

To evaluate the long-term photomechanical stability of the RMH6B fiber, cyclic bending oscillation tests were performed under 80 Hz chopped light illumination (10% duty cycle, 0.1 W, and a spot diameter of 0.6 mm). The angular displacement profiles were recorded at the initial state and after 10 000, 50 000, and 100 000 cycles, respectively. As shown in Fig. S9, the fiber maintained stable oscillatory motion during prolonged actuation, with the oscillation amplitude retaining 94.2%, 88.5%, and 83.2% of its initial value after 10,000, 50,000, and 100,000 cycles, respectively. After re-dyeing in a 1 wt% DR1/isopropanol solution at 50 °C for 3 h, the oscillation amplitude was fully recovered to its initial level, suggesting that the gradual amplitude decay was mainly caused by photobleaching of the DR1 dye rather than irreversible mechanical failure of the fiber.

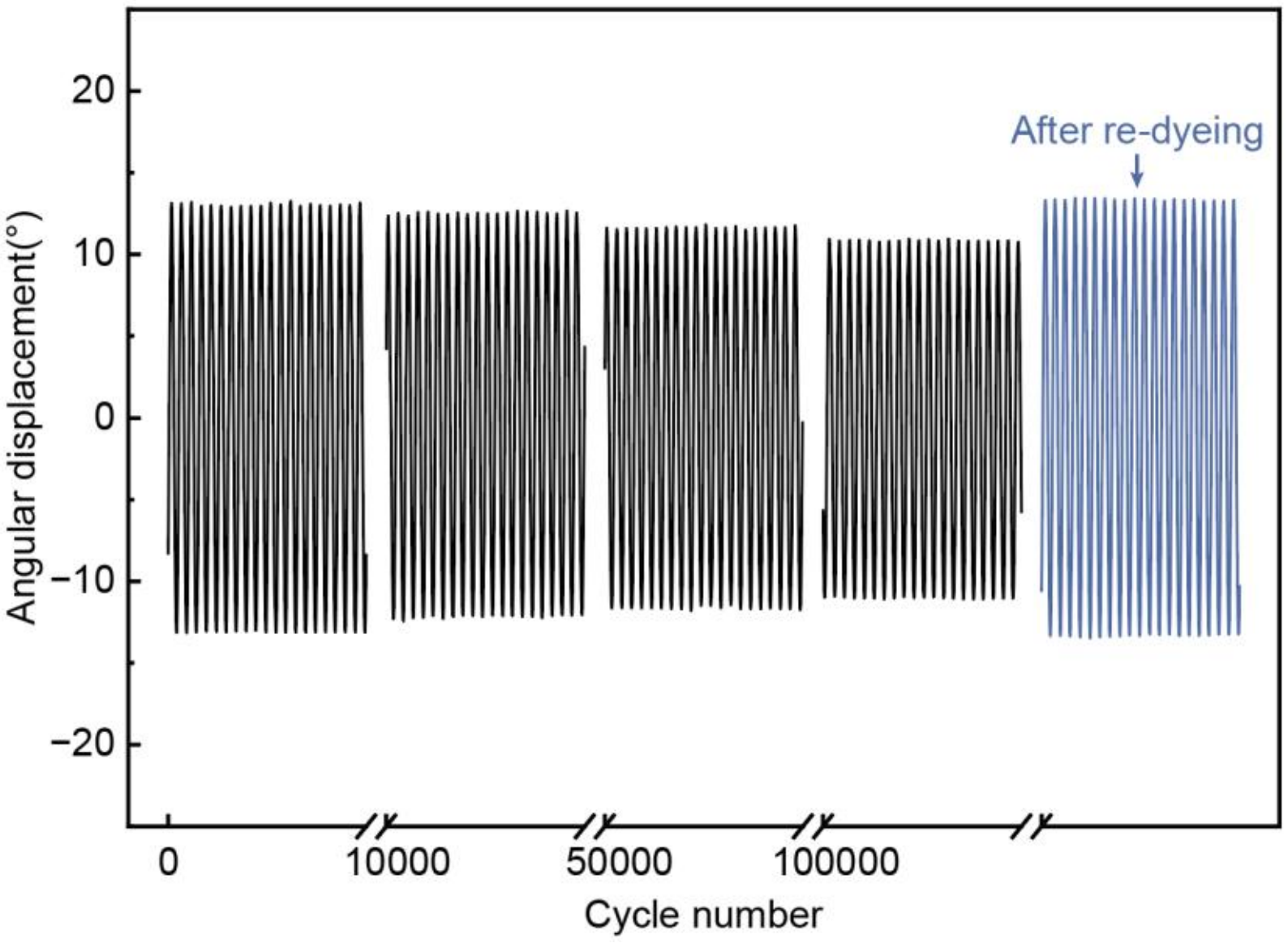

**Fig. S9. Cycling stability of the RMH6B fiber under oscillatory actuation.** Angular displacement profiles recorded at the initial state and after 10 000, 50 000, and 100 000 cycles under 80 Hz chopped light irradiation (10% duty cycle, 0.1 W, spot diameter, 0.6 mm), together with the blue curve showing the oscillation profile after re-dyeing.

# Supplementary Note 2. Characterization of the light-driven flapping-wing robot.

This Supplementary Note 2 provides details on the characterization of the light-driven flapping-wing robot, including weight-supporting flight, quantitative lift measurement, and tunable stroke patterns. The fabricated single-wing prototype weighs 1.22 mg, and its 0.30-mm-diameter LCE fiber is actuated by a 0.6-mm laser spot. At these small mass and length scales, maintaining stable optical excitation and reliably characterizing the weak aerodynamic forces generated during flapping are experimentally challenging. We therefore developed two complementary lever-based approaches: a lever-based balance system for direct visual verification of weight-supporting flight (Note 2.1) and a calibrated force-sensing system for quantitative lift measurement (Note 2.2). Note 2.3 further examines the tunability of the wing-stroke patterns by varying the laser excitation position on the LCE fiber.

## 2.1 Lever-based balance system.

To provide a direct visual demonstration of weight-supporting lift, we constructed a lightweight lever-based balance setup, as shown in Fig. S10. The center of mass of the lever assembly was positioned below the pivot, and equal moment arms were used on both sides of the pivot to stabilize the lever and suppress rapid deflection. The resulting gradual lever motion allowed the laser spot to be manually adjusted relative to the fiber axis during the test, maintaining stable excitation as the lever moved.

Before mounting the flapping-wing robot, the lever was adjusted to a horizontal equilibrium position. The flapping-wing robot was then fixed to one end of the lever. The added robot weight caused the lever to rotate downward about the pivot and settle into a downward-tilted equilibrium position, as shown in Fig. S11.

During the test, a chopped laser beam was focused onto the lateral side of the LCE fiber to activate fiber oscillation and drive insect-like wing flapping. The laser position was manually fine-tuned to maintain stable photothermal excitation as the lever position changed. Notably, the time-averaged laser power was only 0.013 W, and the heated region was confined to a small segment of the LCE fiber away from the flapping wing. Therefore, the contribution of heat-induced convection to the active flight is expected to be negligible. During flapping, passive wing pitching reoriented the wing and adjusted the angle of attack during each half-stroke, resulting in a net upward aerodynamic force over a flapping cycle. This upward force reduced the apparent weight of the device and gradually returned the lever toward the horizontal position, as shown in Movie S4. Neglecting friction at the pivot, recovery of the lever to its initial horizontal equilibrium position under flapping indicates that the time-averaged upward aerodynamic force balances the robot weight, corresponding to a lift-to-weight ratio of unity.

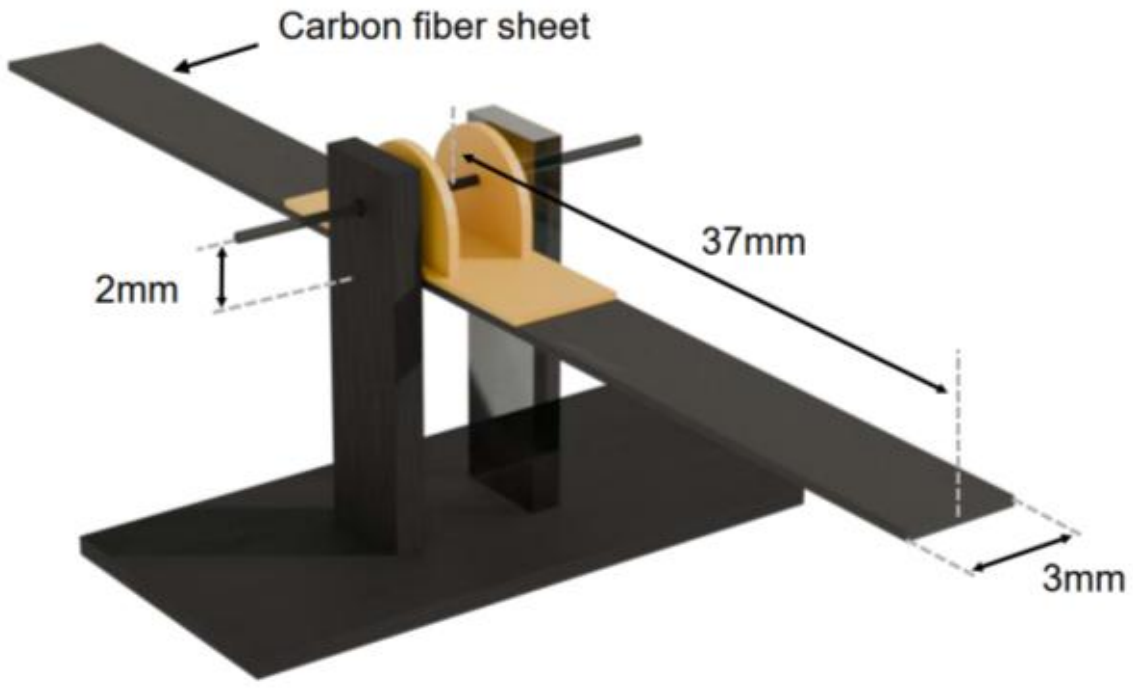

**Fig. S10. Schematic of the lever-based balance system used for weight supporting flight.**

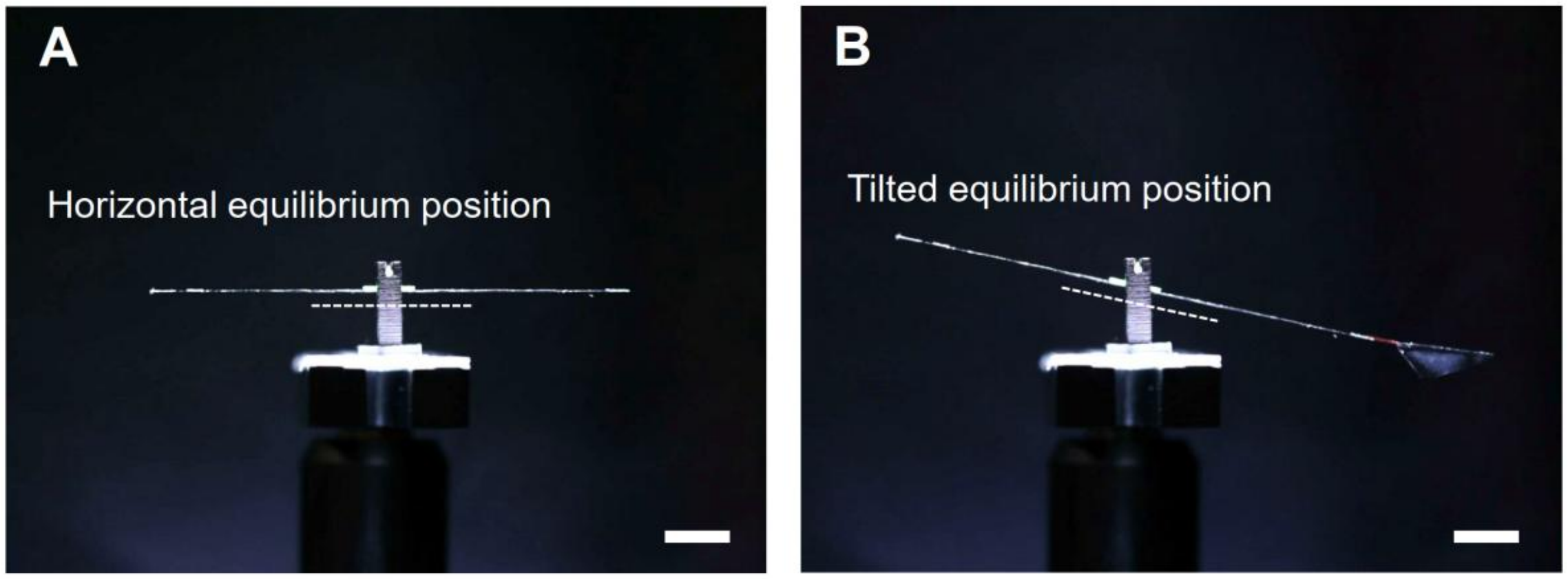

**Fig. S11. Lever-based balance system for weight-supporting flight.** (A) Reference horizontal equilibrium position of the lever. (B) Tilted equilibrium position after mounting the single-wing flapping-wing robot on one side of the lever. Scale bars, 1 cm.

| Category | Parameter | Value |
| --- | --- | --- |
| Actuator | RMH6B fiber diameter | 0.30 mm |
| | RMH6B fiber length | 5 mm |
| | RMH6B fiber mass | 0.39 mg |
| Airframe | Carbon fiber thickness | 100 μm |
| Wing | Mylar film thickness | 3 μm |
| | Wing span | 15 mm |
| | Wing aspect ratio | 5.5 |
| Wing hinge | Hinge width / height | 1.65 mm / 0.27 mm |
| Robot | Single-wing flapping wing robot mass | 1.22 mg |
| | Single-wing flapping wing robot average lift-to-weight ratio | 1.6 |

**Table S3. Structural and performance parameters of the single-wing flapping-wing robot.**

## 2.2 Force measurement system.

The lift generated by the flapping-wing system was measured using a lever-based force-sensing setup. As shown in Fig. S12, the flapping system was mounted on one side of a lightweight rigid lever, while the opposite side of the lever was brought into contact with the output tube of a calibrated force transducer. The force transducer measured the vertical reaction force transmitted through the lever during wing flapping.

Force signals during flapping were measured using a 403C force transducer (Aurora Scientific), with a maximum force range of ± 5.0 mN, a force resolution of 0.5 μN. The voltage output from the force transducer was recorded using a RTC1002 oscilloscope (Rohde & Schwarz) at a sampling interval of $2.3 \times 10^{-5}$ s, enabling time-resolved acquisition of the dynamic force signal.

During measurement, the force transducer was fixed with its sensing axis perpendicular to the lever to minimize lateral loading and frictional effects at the contact point. A small preload was applied at the transducer contact point to maintain continuous contact between the lever and the transducer throughout the measurement. The transducer was positioned away from the flapping wing to minimize disturbance, while the lever transmitted the aerodynamic force to the transducer.

The instantaneous lift was obtained from the baseline-corrected force signal according to the torque balance of the lever:

$$L(t) = \frac{l_s}{l_w}\left[F_s(t) - F_{s,0}\right], \tag{S30}$$

where $F_s(t)$ is the force recorded by the sensor, $F_{s,0}$ is the static baseline force, $l_s$ is the distance from the pivot to the sensor contact point, and $l_w$ is the distance from the pivot to the flapping-wing robot. To minimize the influence of baseline drift, $F_{s,0}$ was determined separately for each trial as the mean sensor output over a 0.5 s interval after laser switch-off, once the residual oscillations had subsided. The mean lift was then obtained by averaging the baseline-corrected $L(t)$ over the final 2 s of laser illumination.

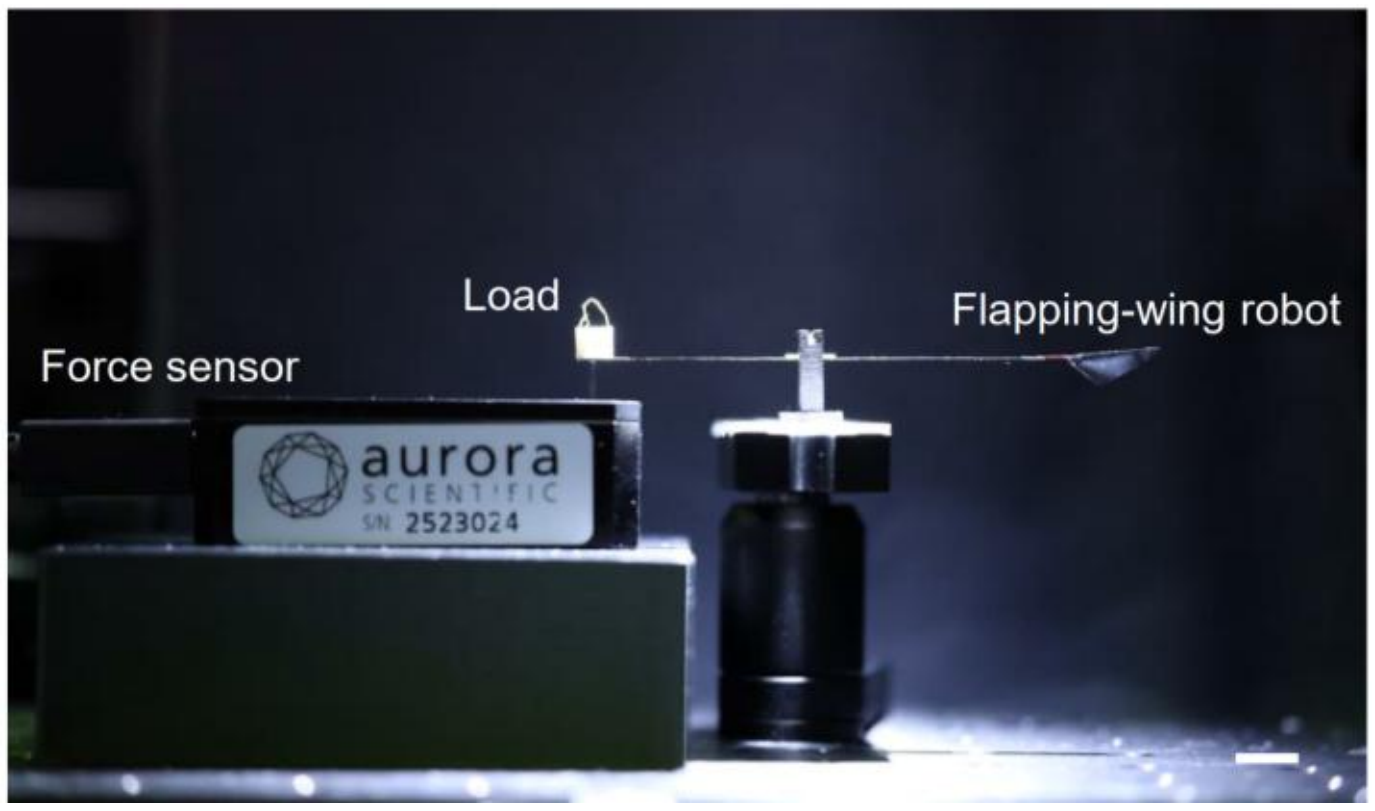

**Fig. S12. Experimental setup for quantitative lift measurement of the light-driven flapping-wing robot.** The lever-based balance system was coupled to a force sensor for lift measurement. Scale bar: 1 cm.

## 2.3 Tunable stroke patterns.

The flapping-wing robot was positioned horizontally, with a chopped laser beam directed vertically downward onto the fiber (23 Hz, 10% duty cycle, 0.13 W, and a spot diameter of 0.6 mm). The laser spot was sequentially shifted in 30-μm increments along a direction perpendicular to the fiber axis, and the corresponding wing motion at each position was recorded using a high-speed camera (FASTCAM Mini AX100, Photron). Lateral displacement of the laser spot changed the position of the heated region within the fiber cross-section, thereby altering the orientation of the photothermal gradient and heat-induced curvature. This change altered the relative lateral and vertical components of the motion transmitted to the wing, generating distinct wingtip trajectories and reversing the trajectory circulation from clockwise to counterclockwise, as shown in Fig. S13.

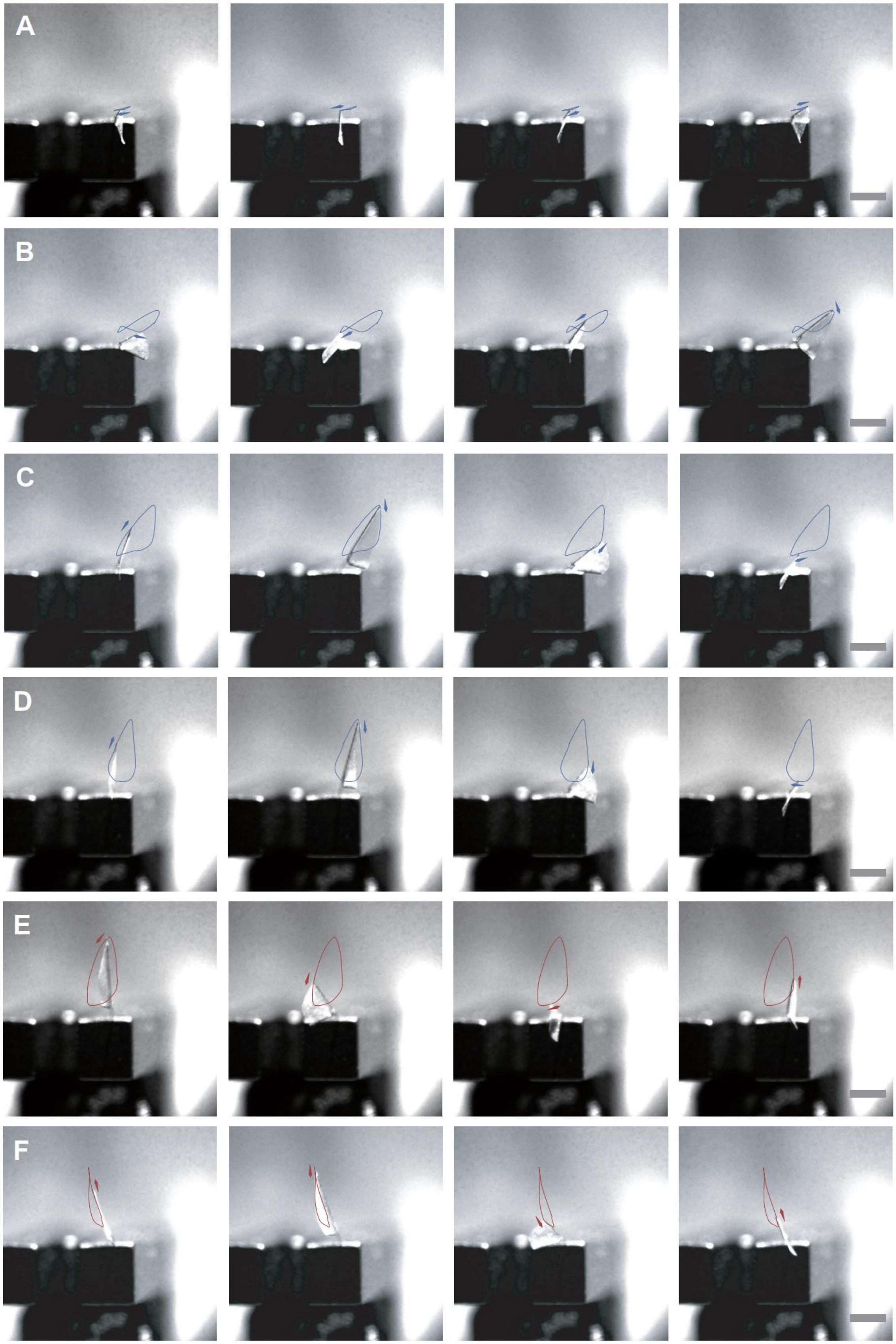

A
B
C
D
E
F

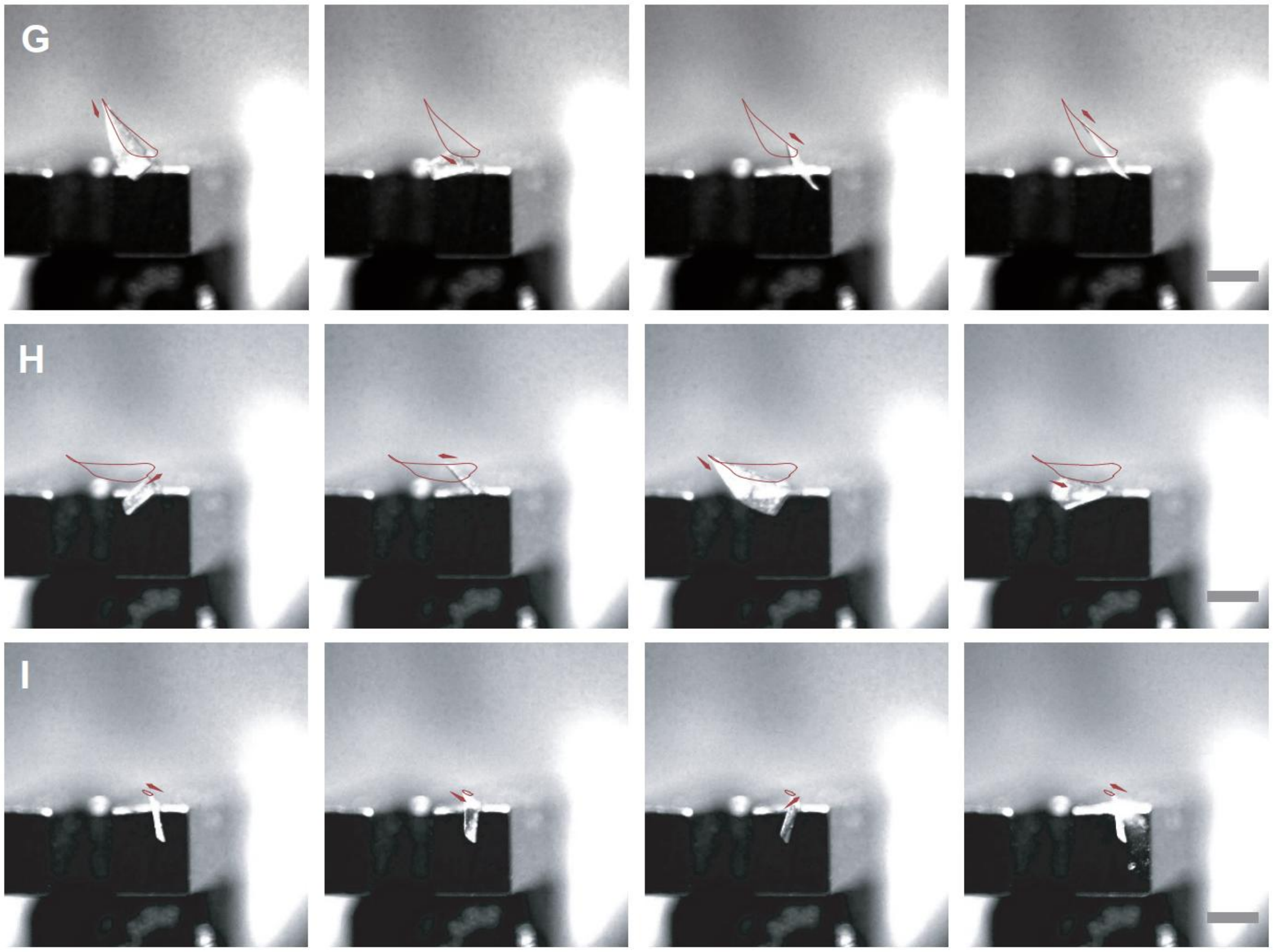

**Fig. S13. Tunable flapping strokes controlled by laser spot position.** (A-I) Representative snapshots of the flapping-wing robot over one cycle under top laser illumination (laser power, 0.13 W; duty cycle, 10%; spot diameter, 0.6 mm; modulation/flapping frequency, 23 Hz; period, ~43 ms). From A to I, the laser spot was shifted laterally in 30-μm increments, altering the cross-sectional distribution of photothermal heating and the resulting bending direction to produce distinct flapping strokes. The colored curves trace the wingtip trajectories, and the arrows indicate the direction of subsequent motion. The wingtip trajectories are clockwise in A-D and counterclockwise in E-I. Scale bars: 5 mm.

# Captions for Movies

**Movie S1. Temperature-dependent strain of RMH6B fibers.** This video shows the reversible contraction and elongation of LCE fibers during heating and cooling in an oil bath.

**Movie S2. Ultra-sharp thermomechanical transition of a RMH6B fiber.** This real-time video shows the abrupt and reversible strain change of an RMH6B LCE fiber during rapid heating and cooling on a temperature-controlled stage under an optical microscope.

**Movie S3. Light-driven oscillation of RMH6B fibers with different lengths.** This video shows the oscillatory motion of the fibers under modulated laser illumination (90 mW beam power, 10% duty cycle, and ~0.6 mm spot diameter). The motion was recorded using a high-speed camera and played back at 0.01× real-time speed.

**Movie S4. Visual demonstration of light-driven flight by an LCE-based flapping-wing robot prototype.** This video shows the recovery of a lever-based balance to its horizontal position due to lift generated by periodic wing flapping under modulated laser illumination (130 mW beam power, 10% duty cycle, and ~0.6 mm spot diameter). The laser spot was slowly adjusted to increase its overlap with the fiber and maintain stable photothermal excitation. The video is played back at 0.25× real-time speed.

**Movie S5. Light-driven flapping motion of an LCE-based flapping-wing robot prototype.** This video shows the periodic wing flapping driven by an RMH6B fiber under modulated laser illumination (130 mW beam power, 10% duty cycle, and ~0.6 mm spot diameter). The motion was recorded using a high-speed camera and played back at 0.0125× real-time speed.